\documentclass[%
twocolumn,
superscriptaddress,
 amsmath,amssymb,
 aps,
 prx,
]{revtex4-2}

\usepackage{graphicx}%
\usepackage{dcolumn}%
\usepackage{bm}%
\usepackage{hyperref}%
\usepackage{physics}
\usepackage{mathtools}
\usepackage{mathrsfs}
\usepackage{siunitx}
\usepackage{babel}

\DeclareFontFamily{U}{mathx}{\hyphenchar\font45}
\DeclareFontShape{U}{mathx}{m}{n}{<-> mathx10}{}
\DeclareSymbolFont{mathx}{U}{mathx}{m}{n}
\DeclareMathAccent{\widebar}{0}{mathx}{"73}

\newcommand{\schro}{Schr{\"o}dinger}
\usepackage[normalem]{ulem}
\usepackage{xcolor}
\definecolor{amber}{rgb}{1,0.49,0}
\definecolor{darkgreen}{rgb}{0,0.55,0}
\definecolor{tangerine}{rgb}{0.944,0.522,0}
\definecolor{verde}{rgb}{0.,0.6,0}
\definecolor{rosso}{rgb}{0.9,0.0,0.2}
\definecolor{magenta}{rgb}{0.9,0.2,0.9}

\usepackage{todonotes}
\usepackage{orcidlink}

\usepackage{textcomp}

\renewcommand{\selectlanguage}[1]{}

\begin{document}

\title{
A unifying approach to generative denoising and classical and quantum annealing}

\author{Alfredo Fiorentino\,\orcidlink{0000-0002-3048-5534}}\email{alfredo.fiorentino@psi.ch}
\affiliation{%
  PSI Center for Scientific Computing, Theory and Data, 5232 Villigen PSI, Switzerland }%
\affiliation{%
National Centre for Computational Design and Discovery of Novel Materials (MARVEL), 5232 Villigen PSI, Switzerland}%
\author{Timo Reents\,\orcidlink{0009-0009-9115-3996}}
\affiliation{%
  PSI Center for Scientific Computing, Theory and Data, 5232 Villigen PSI, Switzerland }%
\affiliation{%
National Centre for Computational Design and Discovery of Novel Materials (MARVEL), 5232 Villigen PSI, Switzerland}%
\author{Filippo Montorsi\,\orcidlink{0009-0008-8502-3151}}
\affiliation{Dipartimento di Scienze Fisiche, Informatiche e Matematiche, Universit\`a degli Studi di Modena e Reggio Emilia (UNIMORE), 41125 Modena, Italy}
\author{Enrico Drigo\,\orcidlink{0000-0002-1797-2987}}
\affiliation{Pritzker School of Molecular Engineering, University of Chicago, Chicago, Illinois 60637, USA}
\author{Giovanni Pizzi\,
\orcidlink{0000-0002-3583-4377}}
\affiliation{%
  PSI Center for Scientific Computing, Theory and Data, 5232 Villigen PSI, Switzerland }%
\affiliation{%
National Centre for Computational Design and Discovery of Novel Materials (MARVEL), 5232 Villigen PSI, Switzerland}%
\author{Federico Grasselli\,\orcidlink{0000-0003-4284-0094}}
\affiliation{Dipartimento di Scienze Fisiche, Informatiche e Matematiche, Universit\`a degli Studi di Modena e Reggio Emilia (UNIMORE), 41125 Modena, Italy}
\affiliation{Istituto Nanoscienze -- CNR, S3, 41125 Modena, Italy}
\author{Nicola Marzari\,\orcidlink{0000-0002-9764-0199}}
\affiliation{%
  PSI Center for Scientific Computing, Theory and Data, 5232 Villigen PSI, Switzerland }%
\affiliation{%
National Centre for Computational Design and Discovery of Novel Materials (MARVEL), 5232 Villigen PSI, Switzerland}%
\affiliation{%
Theory of Condensed Matter, Cavendish Laboratory, University of
Cambridge, Cambridge, CB3 0US, United Kingdom}%

\date{December 21, 2026}

\begin{abstract}
Finding the optimal atomic configuration under given thermodynamic or chemical conditions is a central challenge in materials science.
A wide range of approaches has been proposed for this task, from simulated and quantum annealing to score-based denoising with generative models.
However, no method is considered universally optimal, and systematic comparisons are often lacking, limiting our ability to understand, select, and improve these strategies.
In this work, we propose a unifying perspective on annealing and denoising methods through a twofold analysis.
First, we highlight their common adiabatic structure by using the mapping between the Fokker--Planck equation and an imaginary-time quantum evolution, whose Hamiltonian depends on the control parameter of each method.
This unified adiabatic framework allows us to identify qualitative differences between the methods and to design more efficient control-parameter schedules for illustrative problems. Second, we analyze the properties of the force field driving the optimization.
Simulated annealing, quantum annealing, and simulated quantum annealing rely on the Born--Oppenheimer potential, whereas score-based generative models are driven by the score, a data-dependent pseudo-force field.
Taking silicon recrystallization as a challenging test case, we characterize the ruggedness of the score field and of a machine-learning interatomic potential through an analysis of local minima and diffusivity.
This twofold analysis paves the way toward systematic improvements of control-parameter schedules and toward an informed choice of the most suitable landscape.

\end{abstract}

\maketitle

\section{Introduction}

In 1988, the editor of \emph{Nature}, John Maddox, wrote: ``One of the continuing scandals in the physical sciences is that it remains in general impossible to predict the structure of even the simplest crystalline solids from a knowledge of their chemical composition''~\cite{maddox_crystals_1988}.
The structure is the starting point for computing almost any property of a material, and predicting it from the composition alone would allow new materials to be searched for before they are synthesized.

Much progress has been made since then.
Electronic-structure methods provide accurate energies for candidate structures~\cite{marzari_electronic_2021}, and machine-learning interatomic potentials extend them to larger systems and longer times~\cite{behler_generalized_2007,deringer_machine_2019}.
Many strategies have been developed to search the resulting energy landscapes~\cite{oganov_structure_2019}: simulated and quantum annealing~\cite{kirkpatrick1983optimization,kadowaki1998quantum}, random structure searching~\cite{pickard_ab_2011}, evolutionary and genetic algorithms~\cite{oganov_crystal_2006,barron1999genetic}, particle-swarm optimization~\cite{wang_crystal_2010}, and basin and minima hopping~\cite{wales1997global,goedecker_minima_2004}.
More recently, generative models trained on databases of known structures have been used to propose candidates directly~\cite{xie_crystal_2022,jiao_crystal_2023,zeni_generative_2025}.

Yet no method is best for every problem, because all of them face the same obstacle.
Atomic-scale structure prediction is ultimately a problem of exploring rugged, high-dimensional landscapes. Under typical thermodynamic or chemical conditions, a material may admit a vast number of energetically competing configurations, separated by barriers that make the most relevant structures difficult to sample.
The multiplicity of metastable basins is the central obstacle for traditional search algorithms and generative approaches to materials discovery.
Understanding why one method succeeds where another fails requires separating how the landscape is explored from the landscape itself.
Annealing methods are well suited to this question, because a single control parameter governs the exploration.

In this work, we focus on four paradigms that guide the search toward physically meaningful configurations.
Simulated annealing (SA)~\cite{kirkpatrick1983optimization} methods introduce thermal fluctuations whose amplitude is slowly reduced, allowing the system to explore the landscape broadly at high temperature and to progressively localize near low-energy regions. Quantum annealing (QA)~\cite{amara1993global,kadowaki1998quantum,brooke1999quantum,farhi2000quantum} exploits quantum-mechanical delocalization and tunneling to sample classically separated regions of configuration space.
Simulated quantum annealing (SQA), instead, reproduces quantum fluctuations through a classical stochastic process, typically path-integral Monte Carlo~\cite{gregor2005minimization,stella2006monte}, diffusion Monte Carlo~\cite{finnila1994quantum,inack_simulated_2015}, or path-integral molecular dynamics~\cite{fiorentino2026quantum}.
Although SQA samples the equilibrium properties of a quantum system, it does not reproduce the genuine coherent real-time dynamics of QA.
Finally, denoising through score-based generative models (SGMs), also known as diffusion models,~\cite{song2021scorebased,zeni_generative_2025,reents2026score,hessmann2026generative} has recently emerged as a powerful tool for sampling and optimization.
SGMs evolve a starting broad distribution by iteratively applying a learned score function, $\mathbf s_\theta(\mathbf x,\sigma)\simeq\nabla_{\mathbf x}\log\rho_\sigma(\mathbf x)$, to concentrate probability near the target data distribution.
The score $\mathbf s_\theta$, which we refer to as the \emph{score field}, can be interpreted as a data-driven pseudo-force field~\cite{song2021scorebased,hessmann2026generative}.

For a continuous configurational problem, the standard QA dynamics reads
\begin{align}
i\hbar\partial_t |\Psi(t)\rangle
&=
\hat H_{\rm QA}(t)|\Psi(t)\rangle,
\nonumber\\
\hat H_{\rm QA}(t)
&=
\lambda(t)\hat K+\hat V_{\rm BO},
\nonumber\\
\hat K
&=
-\sum_{i=1}^{N_{\rm at}}
\frac{\hbar^2}{2m_i}\nabla_i^2 .
\label{eq:QA_Hamiltonian}
\end{align}
$\hat V_{\rm BO}$ is the physical Born--Oppenheimer potential-energy operator and $\lambda(t)$ is an external time-dependent parameter.
When $\lambda$ is large, the ground state is delocalized by quantum fluctuations; as $\lambda(t)$ decreases, the dynamics progressively localizes near a minimum of $V_{\rm BO}$; the limit $\lambda\to0$, in which the kinetic term vanishes, is the classical limit, where the ground state collapses onto the global minimum of $V_{\rm BO}$.  In this work, we study the imaginary-time QA:
\begin{align}
-\hbar\partial_\tau|\Psi(\tau)\rangle
=
\hat H_{\rm QA}(\tau)|\Psi(\tau)\rangle.
\label{eq:QA_imaginary_time}
\end{align}
The imaginary-time evolution shares the instantaneous Hamiltonian, and hence the spectrum and eigenstates, of real-time QA, but it is not unitary: after expanding $|\Psi\rangle$ on the instantaneous eigenstates, each excited component is damped by a factor $e^{-(E_j-E_0)\Delta\tau/\hbar}$, where $E_0$ is the ground-state energy.
Under the adiabatic approximation, $\ket{\Psi(\tau)}$ follows the instantaneous ground state~\cite{stella2005optimization,santoro2006optimization,born1928beweis,farhi2000quantum}.

Let $|0(\lambda)\rangle$ be the instantaneous ground state and $|j(\lambda)\rangle$ the instantaneous excited eigenstates of $\hat H_{\rm QA}(\lambda)$, with eigenvalues $E_0(\lambda)$ and $E_j(\lambda)$.
In the case of a system with a non-degenerate spectrum, the standard adiabatic condition is~\cite{albash_adiabatic_2018}
\begin{align}
\frac{
\hbar|\dot\lambda|
\left|
\langle j(\lambda)|\partial_\lambda \hat H_{\rm QA}|0(\lambda)\rangle
\right|
}{
|E_j(\lambda)-E_0(\lambda)|^2
}
\ll 1
\label{eq:adiabatic_condition}
\end{align}
for all relevant excited states $\ket{j}$.
The instantaneous spectral gap, $|E_j(\lambda)-E_0(\lambda)|$, provides a quantitative diagnostic for convergence and a guide for designing annealing schedules, i.e., the time dependence $\lambda(t)$ of the control parameter.

Here, building on previous work~\cite{stella2005optimization,inack_simulated_2015,halmos_score_2026}, we unify SA, QA, SQA, and score-based denoising within a single adiabatic framework.
Under broad assumptions, the dynamics of SA, SQA, and denoising can be described by a Fokker--Planck equation~\cite{risken1989fokker,parisi1988statistical,baroni1999reptation,stella2005optimization,baroni2022stochastic,inack_simulated_2015,song2021scorebased}, which can be mapped to a time-dependent \schro\ equation in imaginary time~\cite{stella2005optimization,halmos_score_2026}.
In conjunction with the Hamiltonian formulation of QA, this connection exposes a common adiabatic structure in which a control parameter---temperature in SA, quantum delocalization in QA and SQA, and noise level $\sigma$ in SGMs---drives the system from a broad, delocalized distribution toward one concentrated near low-energy or high-probability regions.
Thus, QA, SA, SQA, and denoising can be compared via spectral quantities, such as instantaneous gaps and low-energy eigenmodes.

On the one hand, SA, QA, and SQA are grounded in a physical Born--Oppenheimer landscape; on the other hand, denoising relies on the score, a data-dependent pseudo-force field~\cite{hessmann2026generative} that drives noisy configurations toward structures consistent with the training dataset.
In this work, we compare the exploration mechanisms and the force-field landscapes.
We analyze the score field of the MatterGen model~\cite{zeni_generative_2025} and a machine-learning interatomic potential (MLIP), the neuroevolution potential (NEP)~\cite{fan_gpumd_2022}, for a paradigmatic case of a glass-forming material: silicon.

The manuscript is organized as follows.
First, in Sec.~\ref{sec:theory}, we introduce the theoretical framework connecting overdamped Langevin dynamics to an effective imaginary-time quantum Hamiltonian, focusing on slowly varying parameters and the adiabatic limit.
Then, in Sec.~\ref{sec:double_well}, we solve the resulting time-dependent Hamiltonians for an asymmetric double-well potential, evaluating the ability of each method to follow the adiabatic ground state; in Sec.~\ref{sec:noise_adiabatic} we perform the same analysis for denoising on the corresponding bimodal data distribution, comparing two parametrizations of the noise.
We then focus on the reconstruction of crystalline silicon from amorphous structures (Sec.~\ref{sec:mattergen}), highlighting similarities and differences between the score field and a physical potential through an analysis of local minima and diffusivity as functions of noise or temperature.
Finally, we present our conclusions in Sec.~\ref{sec:conclusions}.

\begin{figure*}[phbt]
    \centering
    \includegraphics[width=0.9\textwidth]{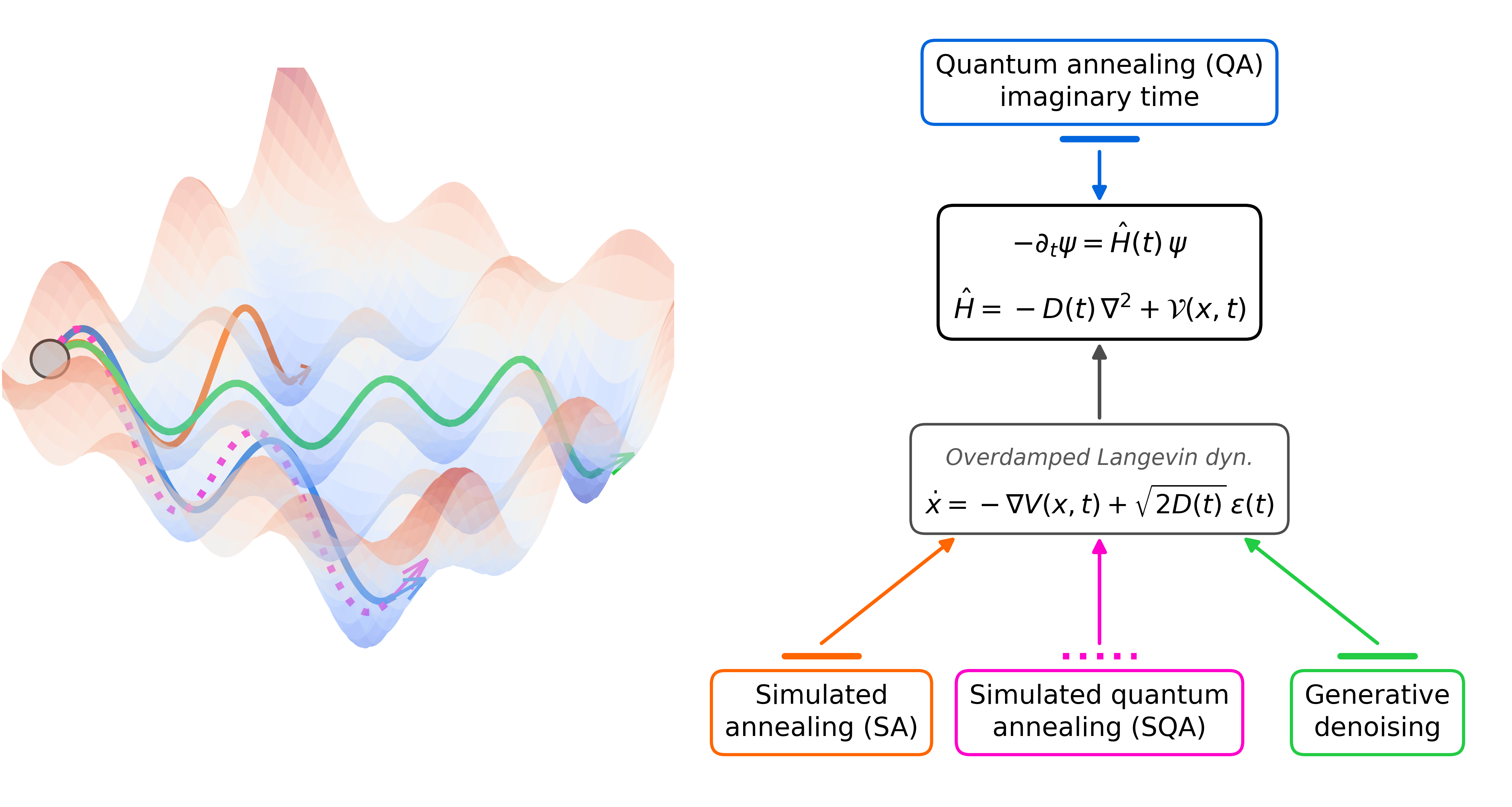}
    \caption{
    Left: conceptual illustration of a rugged optimization landscape, showing different exploration paths.
    Right: the unifying adiabatic framework into which all four methods are cast, governed by the effective imaginary-time \schro\ equation of Eq.~\eqref{eq:FP_Hamiltonian}.
    With the exception of QA, every method is described here through an overdamped Langevin dynamics [Eq.~\eqref{eq:overdamped_langevin}] that samples the corresponding instantaneous density.
    The trajectories in the left panel are illustrative; QA and SQA share the same path because SQA samples the equilibrium density of the QA Hamiltonian.
    }
    \label{fig:landscape}
\end{figure*}

\section{Theory}
\label{sec:theory}

\subsection{From Langevin dynamics to an effective quantum Hamiltonian}\label{sec:langevin_to_H}

We now recall the minimal ingredients of the Fokker--Planck to imaginary-time \schro\ mapping, schematically summarized in Fig.~\ref{fig:landscape}.
The detailed derivation, including the role of explicitly time-dependent parameters, is given in Appendix~\ref{app:FP_mapping}.

Let us consider an overdamped Langevin dynamics in a potential $U(\mathbf x,\lambda)$,
\begin{align}
\dot{\mathbf x}
=
-\mu\nabla U(\mathbf x,\lambda)
+
\sqrt{2D_0}\boldsymbol\epsilon(t),
\label{eq:overdamped_langevin}
\end{align}
where $\mu$ is the mobility, which for a particle of mass $m$ subject to a friction rate $\gamma$ reads $\mu=1/(m\gamma)$, $D_0$ is a diffusive parameter and $\boldsymbol\epsilon$ is a random variable with $
\langle \epsilon_{i}(t)\epsilon_{j}(t')\rangle
=
\delta_{ij}\delta(t-t')$.
Hereafter, we set $\mu=1$ and $\hbar=1$.
At fixed $\lambda$, the associated Fokker--Planck equation
\begin{align}
    \partial_t \rho = \grad\cdot\left(\grad U(\mathbf x, \lambda)\rho\right) + D_0\nabla^2 \rho \label{eq: FP}
\end{align} has an equilibrium density solution $\rho_{\rm eq}(\mathbf x,\lambda)\propto e^{-U(\mathbf x,\lambda)/D_0}.$
Introducing $\Phi(\mathbf x,\lambda)=-\log\rho_{\rm eq}(\mathbf x,\lambda)$, defined up to an additive constant, the transformation $\rho=e^{-\Phi/2}\psi$ maps the Fokker--Planck equation~\cite{risken1989fokker} to an imaginary-time \schro\ equation,
\begin{align}
-\partial_t\psi
&=
\hat{\mathcal H}_{\rm FP}\,\psi,
\nonumber\\
\hat{\mathcal H}_{\rm FP}
&=
\hat H_{\rm FP}(\lambda)
-\frac{1}{2}\partial_t\Phi(\mathbf x,\lambda(t)),
\nonumber\\
\hat H_{\rm FP}(\lambda)
&=
-D_0\nabla^2
+
\mathcal V_{\rm FP}(\mathbf x,\lambda).
\label{eq:FP_Hamiltonian}
\end{align}
The additional term $-\partial_t\Phi/2$ arises from the explicit time dependence of $\Phi$.
For an annealing protocol, it becomes the rate (gauge) term~\cite{halmos_score_2026} $-\frac{1}{2}\dot\lambda\,\partial_\lambda\Phi$, which depends on the rate of change $\dot\lambda$ and has no counterpart in QA. At constant $\lambda$ it vanishes, and the full generator $\hat{\mathcal H}_{\rm FP}$ reduces to the instantaneous Hamiltonian $\hat H_{\rm FP}(\lambda)$, which depends only on the current value of $\lambda$ and contains the effective potential
\begin{align}
\mathcal V_{\rm FP}(\mathbf x,\lambda)
=
\frac{D_0}{4}
|\nabla\Phi(\mathbf x,\lambda)|^2
-
\frac{D_0}{2}
\nabla^2\Phi(\mathbf x,\lambda).
\label{eq:effective_potential_phi}
\end{align}
The ground-state wavefunction of $\hat H_{\rm FP}(\lambda)$ is~\cite{risken1989fokker,baroni1999reptation,stella2005optimization}
\[
\psi_{0}(\mathbf x,\lambda)\propto
e^{-\Phi(\mathbf x,\lambda)/2}
=
\sqrt{\rho_{\rm eq}(\mathbf x,\lambda)}.
\]
Thus, the stationary distribution of the stochastic dynamics coincides with the ground-state probability density of the effective Hamiltonian.
For slowly varying protocols---here, a protocol denotes a dynamics together with its schedule $\lambda(t)$---one can apply the same adiabatic formalism used in QA to $\hat H_{\rm FP}(\lambda)$, with its instantaneous eigenvalues and eigenstates.
As in Eq.~\eqref{eq:adiabatic_condition}, the quality of the adiabatic following is then controlled by the instantaneous spectrum of $\hat H_{\rm FP}$ and by matrix elements of $\partial_\lambda\hat H_{\rm FP}$.
For slow annealing schedules, the rate term leaves this spectrum unchanged, but, being of order $\dot\lambda$ like the non-adiabatic coupling, it doubles the latter: the adiabatic condition acquires a factor of two on the left-hand side (Appendix~\ref{app:FP_mapping}).

In the following, we focus on the instantaneous Hamiltonian $\hat H_{\rm FP}(\lambda)$, Eq.~\eqref{eq:FP_Hamiltonian}, which allows us to study the different annealing protocols and denoising schemes by comparing their equilibrium densities and spectra.
This choice is not a limitation of the approach, since the evolutions with $\hat H_{\rm FP}$ and with $\hat{\mathcal H}_{\rm FP}$ can both be integrated numerically; it is justified for two reasons.
First, for slow annealing schedules, both evolutions are controlled by the same instantaneous spectrum and eigenstates, those of $\hat H_{\rm FP}(\lambda)$.
Second, near convergence, the probability of not ending in the final ground state differs between the two evolutions only by a numerical factor, about four for every Fokker--Planck protocol (Appendix~\ref{app:FP_mapping}).
The instantaneous Hamiltonian therefore provides sufficient information to understand the differences between the annealing methods.
\subsection{Equilibrium densities and effective potentials}

The analysis detailed in the subsection above shows that, once an instantaneous equilibrium density is specified, an effective Hamiltonian follows.
The central object of this work is $\Phi(\mathbf x,\lambda)=-\log\rho_{\rm eq}(\mathbf x,\lambda),$ and the corresponding effective potential determined by the derivatives of $\Phi$ in Eq.~\eqref{eq:effective_potential_phi}.
SA, SQA, and SGMs  differ mainly in the definition of $\rho_{\rm eq}$.

In SA, one specializes the generic Langevin dynamics to the physical Born--Oppenheimer potential, Eq.~\eqref{eq:overdamped_langevin}, with the Einstein relation $D_0=\mu k_{\rm B}T=k_{\rm B}T=1/\beta$, and the equilibrium density becomes the classical Boltzmann distribution,
\begin{align}
\rho_{\rm eq}^{\rm SA}(\mathbf x;\beta)
\propto
e^{-\beta V_{\rm BO}(\mathbf x)}.
\label{eq:rho_SA}
\end{align}
Thus, $\Phi_{\rm SA}=\beta V_{\rm BO}$, and the effective potential, Eq.~\eqref{eq:effective_potential_phi}, is directly determined by the physical interatomic potential.

In SQA, the equilibrium density is the diagonal part of a quantum Boltzmann distribution.
SQA samples, at finite temperature, the same Hamiltonian $\hat H_{\rm QA}(\lambda)$ of Eq.~\eqref{eq:QA_Hamiltonian}, with eigenvalues $E_n(\lambda)$ and eigenstates $\varphi_n(\mathbf x;\lambda)$:
\begin{align}
\rho_{\rm eq}^{\rm SQA}(\mathbf x;\beta,\lambda)
&=
\frac{
\langle \mathbf x|
e^{-\beta\hat H_{\rm QA}(\lambda)}
|\mathbf x\rangle
}{
Z_{\rm Q}
}
\nonumber\\
&=
\frac{
\sum_n e^{-\beta E_n(\lambda)}
|\varphi_n(\mathbf x;\lambda)|^2
}{
\sum_n e^{-\beta E_n(\lambda)}
}.
\label{eq:rho_SQA}
\end{align}

Formally, the associated potential $\Phi_{\rm SQA}(\mathbf x;T,\lambda)=-\log\rho_{\rm eq}^{\rm SQA}$ depends both on temperature and on the quantum delocalization parameter $\lambda$.
In the zero-temperature limit, $\rho_{\rm eq}^{\rm SQA}$ reduces to the density of the instantaneous quantum ground state.
In the classical limit $\lambda\to0$, the diagonal quantum Boltzmann density reduces to the classical Boltzmann density. Defining the SQA potential through the logarithm of the quantum density is useful for establishing the analogy with QA, SA, and denoising, and for studying illustrative numerical problems. In practical simulations, however, the quantum equilibrium physics can be accessed through path-integral methods~\cite{gregor2005minimization,stella2006monte,fiorentino2026quantum}, which introduce an extended classical system of replicas, perturbatively through effective Feynman--Hibbs-like potentials~\cite{feynman1966quantum}, or through effective potentials learned from path-integral simulations~\cite{musil_quantum_2022,shen_rigorous_2026}. Thus, practical simulations do not require knowing the quantum density beforehand. All these schemes share the same basic structure: a classical system evolving on an effective landscape shaped by quantum fluctuations and controlled by $\lambda$. The overdamped Langevin dynamics considered here is a prototype of this structure. The relaxation rates, and therefore how slowly $\lambda$ must be varied to remain adiabatic, may instead depend on the specific implementation.

For SGM denoising, the instantaneous target density is
not determined by an explicit physical Hamiltonian or potential, but by the
data distribution at a given noise level. Following the stochastic
differential equation (SDE) formulation of
Ref.~\cite{song2021scorebased}, and writing time as increasing along the
denoising direction, the dynamics reads
\begin{align}
\dot{\mathbf x}
=
-\mathbf f(\mathbf x,t)
+
g^2(t)\mathbf s(\mathbf x,\sigma(t))
+
\sqrt{2}\,g(t)\boldsymbol\epsilon(t),\label{eq: sde langevin reverse}
\end{align}
where $\mathbf f(\mathbf x,t)$ is the known deterministic drift used in
the forward corruption process, $g(t)$ controls the stochastic noise
amplitude~\footnote{Ref.~\cite{song2021scorebased} uses the stochastic
amplitude $g(t)$ rather than $\sqrt{2}\,g(t)$. At fixed $\sigma$ and for
$\mathbf f=0$, that convention gives $\rho_\sigma^2$ as the instantaneous
stationary density, whereas the Langevin normalization adopted here gives
$\rho_\sigma$. The dynamics considered here is thus an annealed Langevin dynamics, which follows
$\rho_\sigma$ only adiabatically, whereas the reverse-time SDE of Ref.~\cite{song2021scorebased}
reproduces the marginals exactly, for an exact score.}, and $\mathbf s$ is the score of the noisy data distribution,
defined as
\begin{align}
\mathbf s(\mathbf x,\sigma)
=
\nabla_{\mathbf x}\log\rho_\sigma(\mathbf x).
\end{align}

Here $\rho_\sigma$ denotes the data distribution at noise level $\sigma$, also called the \emph{marginal} density, since it is obtained by integrating out the clean data.
For Gaussian corruption, $\rho_\sigma$ is obtained by convolving the empirical data
distribution with an isotropic Gaussian kernel of width $\sigma$, i.e.\ as a
mixture of Gaussians centered on each data point $\bar{\mathbf x}_i$,
\begin{align}
\rho_\sigma(\mathbf x)
=
\frac{1}{N}
\sum_{i=1}^{N}
\mathcal N(\mathbf x;\bar{\mathbf x}_i,\sigma^2),
\end{align}
where the same noise level $\sigma$ is applied to all data points. The
limit $\sigma\to0$ recovers the empirical data distribution, while
$\sigma\to\infty$ gives a very delocalized density. 
By definition, the exact score can equivalently be expressed through the dimensionless score potential
\begin{align}
\Phi(\mathbf x,\sigma)
&=
-\log\rho_\sigma(\mathbf x),
&
\nabla\Phi(\mathbf x,\sigma)
&=
-\mathbf s(\mathbf x,\sigma).
\label{eq:score_potential}
\end{align}

In the following, we focus on the driftless case, $\mathbf f=0$, although
the extension to a known conservative drift is straightforward~\cite{halmos_score_2026}.
We denote the corresponding Langevin diffusion scale by $g=\sqrt{D_0(\sigma)}$ in Eq.~\eqref{eq: sde langevin reverse}.
The parameter $D_0$ sets the overall timescale of the dynamics. We consider two
choices for its dependence on the noise level, denoted \emph{denoising A} and
\emph{denoising B}. We use $\sigma_V$ for the noise level at which the score
is evaluated, which determines the shape of the effective landscape, and
$\sigma_T$ for the scale controlling the dynamics through
$D_0=\sigma_T^2/2$, in analogy with the thermal relation
$D_0=k_{\rm B}T$ of SA. In case A, the two scales are set equal,
$\sigma_V=\sigma_T=\sigma$, yielding $D_0(\sigma)=\sigma^2/2$.
This choice is also consistent with the so-called variance-exploding (VE)
formulation~\cite{song2021scorebased,zeni_generative_2025} in the standard
case of a geometric (log-spaced) noise schedule.  \footnote{In the conventional
forward-noising parametrization of the VE formulation,
$g^2(t)=d\sigma^2(t)/dt$. For a geometric schedule,
$\sigma(t)=\sigma_{\min}(\sigma_{\max}/\sigma_{\min})^t$, so that
$d\sigma^2(t)/dt=
2\log(\sigma_{\max}/\sigma_{\min})\,\sigma^2(t)$. Hence, for this specific
schedule, the VE diffusion coefficient and $D_0(\sigma)=\sigma^2/2$ have the
same dependence on the noise level, up to an overall constant.}
In case B, the two scales are instead decoupled: $\sigma_V$ is
annealed while $\sigma_T$ is kept fixed, in analogy with SQA, where the
effective quantum delocalization is annealed at fixed temperature. Unless
otherwise specified, case A is understood. The corresponding Fokker--Planck Hamiltonian is again of the form of
Eq.~\eqref{eq:FP_Hamiltonian}, with the effective potential now determined by
the score field. Its effective potential is
\begin{align}
\begin{split}
\mathcal V_{\rm FP}^{\rm den}(\mathbf x,\sigma_V,\sigma_T)
=&
\frac{D_0(\sigma_T)}{4}
|\mathbf s(\mathbf x,\sigma_V)|^2
\\
&+
\frac{D_0(\sigma_T)}{2}
\nabla\cdot\mathbf s(\mathbf x,\sigma_V).
\end{split}
\end{align}
Since $D_0$ multiplies both the kinetic term of Eq.~\eqref{eq:FP_Hamiltonian} and every term of the effective potential, it factorizes out of the denoising Hamiltonian,
\begin{align}
\begin{split}
\hat H_{\rm FP}^{\rm den}(\sigma_V,\sigma_T)
&=
D_0(\sigma_T)\,
\hat h(\sigma_V),\\
\hat h(\sigma_V)
&=
-\nabla^2
+
\frac{1}{4}
|\mathbf s(\mathbf x,\sigma_V)|^2
+
\frac{1}{2}
\nabla\cdot\mathbf s(\mathbf x,\sigma_V).
\end{split}\label{eq:H_den_factorized}
\end{align}
Eq.~\eqref{eq:H_den_factorized} has two consequences that we will use in the following: the instantaneous eigenstates depend on $\sigma_V$ only, so that denoising A and B follow the same adiabatic path of states, with $\psi_0\propto\sqrt{\rho_{\sigma_V}}$; and all eigenvalues, hence the spectral gaps, are proportional to $D_0(\sigma_T)$.
In Eq.~\eqref{eq:H_den_factorized}, $\sigma_V$ fixes the shape of the landscape, while $\sigma_T$ sets the overall pace at which it is explored.
Note that the actual relaxation rates, $D_0(\sigma_T)\,(\epsilon_j-\epsilon_0)$, with $\epsilon_j(\sigma_V)$ being the eigenvalues of $\hat h(\sigma_V)$, depend on both scales: $\sigma_T$ only provides a common prefactor, while the dimensionless gaps, and hence how they change along the schedule, are entirely determined by $\sigma_V$.

It is worth mentioning that in recent implementations of SGMs~\cite{vincent_connection_2011,song2021scorebased,zeni_generative_2025}, a machine-learning model is trained to reproduce the score through a score-matching procedure, $\mathbf s_\theta(\mathbf x,\sigma)\simeq \mathbf s(\mathbf x,\sigma)$. 
In particular, denoising score matching learns the marginal score $\nabla_{\mathbf x}\log\rho_\sigma$ by regressing, for clean--noisy pairs, onto the conditional score $\nabla_{\mathbf x}\log\mathcal N(\mathbf x;\bar{\mathbf x},\sigma^2)$, which is known in closed form; the minimizer of this regression is the marginal score~\cite{song2021scorebased}, so that neither $\rho_\sigma$ nor its score has to be evaluated explicitly.
Since the model is trained to reproduce the score rather than a related scalar potential, the learned field is not necessarily conservative (see Appendix~\ref{app:nonconservative}). Therefore, although we will refer to a score potential in the theoretical analysis, only the score field is directly available in simulations such as MatterGen~\cite{zeni_generative_2025}.

Equations~\eqref{eq:rho_SA}--\eqref{eq:H_den_factorized} summarize the common structure shared by SA, SQA, and SGMs.
Importantly, the effective Hamiltonian, Eq.~\eqref{eq:FP_Hamiltonian}, is controlled by an object of the form $-\log\rho_{\rm eq}$.
In SA, $\rho_{\rm eq}$ is the classical Boltzmann distribution,
in SQA it is the quantum Boltzmann density containing a sum over quantum eigenstates, and finally 
in SGMs it is represented implicitly through the learned score of the noisy data distribution.

\begin{figure*}[!ht]
    \centering
    \includegraphics[width=0.8\textwidth]{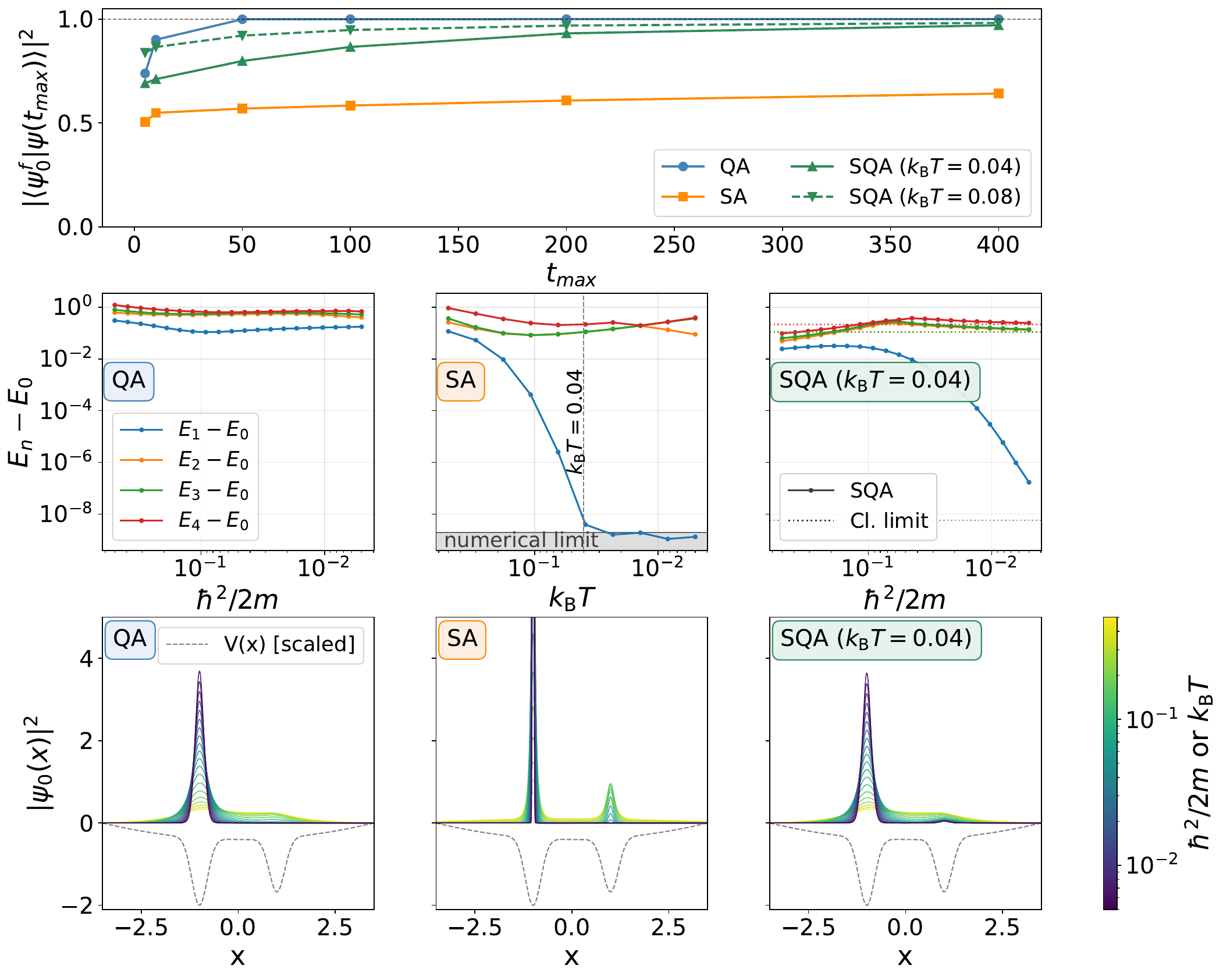}
    \caption{
    Adiabatic annealing on the double-Gaussian-well potential of Eq.~\eqref{eq:toy_potential} using QA, SA, and SQA.
    Top: adiabatic fidelity $|\langle\psi_{0}^{\rm f}|\psi(t_{\max})\rangle|^2$ as a function of the total annealing time $t_{\max}$, for QA, SA, and SQA at two temperatures ($k_{\rm B}T=0.04$ and $0.08$), where $\psi_{0}^{\rm f}=\psi_{0}(t_{\max})$ is the ground state of the final Hamiltonian. Middle row: adiabatic gap along the annealing. The horizontal dotted line in the SQA panel indicates the classical limit of the SQA spectral gap, the vertical dashed line in the SA panel marks the temperature used for SQA, and the shaded area in the same panel indicates the numerical resolution limit (see Appendix~\ref{app:computational}).
    Bottom: sequence of instantaneous ground-state densities $|\psi_{0}(x,\lambda)|^2$ along the annealing schedule (color scale, $\lambda$, labeled $\hbar^2/2m$ for QA and SQA and $k_{\rm B}T$ for SA) for QA, SA, and SQA ($k_{\rm B}T=0.04$), overlaid on the (rescaled) potential $V(x)$ (dashed).
    }
    \label{fig:summary_adiabatic}
\end{figure*}
\section{Numerical experiments}
\label{sec:numerics}
\subsection{Asymmetric double-well potential}
\label{sec:double_well}

To highlight the differences between the various adiabatic mechanisms, we consider a one-dimensional asymmetric double-well built from two Gaussian wells embedded in a weak parabolic confinement,
\begin{align}
V(x)
=
A_1\,
e^{-(x+d/2)^2/2s_1^2}
+
A_2\,
e^{-(x-d/2)^2/2s_2^2}
+
\frac{1}{2}k x^2,
\label{eq:toy_potential}
\end{align}
with $A_1<A_2<0$, so that the well centered at $x=-d/2$ is the global minimum and the one centered at $x=+d/2$ is a shallower, metastable minimum, while the small quadratic term $k$ only confines the problem to a finite region; it also creates a third, negligibly shallow minimum at $x\simeq0$, with barriers of about $6\times10^{-4}$, three orders of magnitude smaller than the inter-well barrier, which plays no role in the dynamics.
Throughout, we use $A_1=-1$, $A_2=-0.8$, $s_1=s_2=0.2$, $d=2$, and $k=0.04$ in arbitrary units, which corresponds to a barrier height of about $1$, and to an energy splitting between the two minima $\Delta V=0.2$.
This landscape reproduces, in a fully controlled one-dimensional setting, the basic multi-basin scenario of Fig.~\ref{fig:landscape}, while allowing the exact spectrum and eigenstates of $\hat H_{\rm QA}(\lambda)$ and $\hat H_{\rm FP}(\lambda)$ to be computed at every point of the schedule.

We propagate QA, SA, and SQA on this potential by direct imaginary-time evolution of the corresponding Hamiltonian, $\hat H_{\rm QA}(\lambda)$ of Eq.~\eqref{eq:QA_Hamiltonian} for QA and the effective Hamiltonian $\hat H_{\rm FP}(\lambda)$ of Eq.~\eqref{eq:FP_Hamiltonian} for SA and SQA, i.e., without the rate term (see Sec.~\ref{sec:langevin_to_H}), with the annealing parameter $\lambda$ (or $k_{\rm B}T$ for SA) evolved along the common logarithmic schedule
\begin{align}
\lambda(t)=\lambda_{\rm i}\left(\frac{\lambda_{\rm f}}{\lambda_{\rm i}}\right)^{t/t_{\max}},
\qquad 0\le t\le t_{\max},
\label{eq:log_schedule}
\end{align}
between a strongly delocalized, $\lambda_{\rm i}=0.5$, and a strongly localized endpoint, $\lambda_{\rm f}=5\times10^{-3}$, for varying total annealing times $t_{\max}$.
In the one-dimensional model we use units where $\hbar^2/2m=1$, so that the QA and SQA kinetic term is $-\lambda\nabla^2$ ($\lambda$ is labeled $\hbar^2/2m$ in the figures); for SA, $\lambda=k_{\rm B}T$.
QA and SA have the same diffusion coefficient $D_0(t)$, so the kinetic term $-D_0(t)\nabla^2$ is identical between the two and any difference in their dynamics can be attributed entirely to the corresponding effective potential $\mathcal V_{\rm FP}(\mathbf x,\lambda)$; SQA instead assumes a fixed $D_0$, while $\lambda$ varies during the simulation.
Figure~\ref{fig:summary_adiabatic} summarizes the results.
The top panel shows the adiabatic fidelity $F=|\langle\psi_{0}^{\rm f}|\psi(t_{\max})\rangle|^2$ between the evolved state and the true instantaneous ground state at the end of the schedule, $\psi_{0}^{\rm f}$, as a function of $t_{\max}$.
The fidelity measures how closely each protocol follows its own instantaneous ground state. This is strongly connected to the probability of ending in the global basin, yet not the same.
For the simulated methods, a higher temperature makes the ground state easier to follow, but the final temperature must be low enough for the final ground state to be practically localized in the right basin.
For instance, if we propagate the full Fokker--Planck dynamics of SQA up to $t_{\max}=400$, the population of the global basin is $92\%$ at $k_{\rm B}T=0.04$ and $80\%$ at $k_{\rm B}T=0.08$ (at equilibrium, $99\%$ and $90\%$), although the fidelity is slightly higher at the higher temperature; for SA it is $63\%$.
The QA fidelity rapidly approaches one as $t_{\max}$ increases, whereas the SA fidelity increases very slowly and remains well below one for all annealing times considered.
The QA behavior reflects a comparatively large inter-basin gap (middle row): reducing $\lambda$ changes the quantum delocalization and the tunneling between the wells, but leaves the physical energy difference $\Delta V$ between the two minima unchanged.
SA behaves differently. At low temperature, its Fokker--Planck potential, $\mathcal V_{\rm FP}^{\rm SA}=\beta|\nabla V_{\rm BO}|^2/4-\nabla^2V_{\rm BO}/2$ (with $\mu=1$), is dominated by the first term, which creates increasingly large barriers away from the stationary points of $V_{\rm BO}$ while vanishing at every one of them (see Appendix~\ref{app:degeneracy}).
Since $\mathcal V_{\rm FP}^{\rm SA}$ depends only on derivatives of $V_{\rm BO}$, in the harmonic approximation each minimum supports a local zero-energy state, irrespective of its physical depth.
The coupling between these basin-localized states becomes exponentially small as $T$ decreases, producing the collapse of the inter-basin spectral gap derived in Appendix~\ref{app:degeneracy}: the SA dynamics freezes before the population has moved to the global minimum, which explains the low final fidelity.
SQA achieves excellent performance compared with SA, although slightly worse than QA for the considered temperatures. This ranking among the methods is well described by the spectral gaps (Fig.~\ref{fig:summary_adiabatic}, middle row): QA has a much larger gap along the adiabatic path than SA, whose gap becomes exponentially small at low temperatures.
The SA gap thus varies over several orders of magnitude along the schedule, and increasingly fast as $k_{\rm B}T$ is reduced. Since the relaxation time grows exponentially at low temperature, the cooling should in general slow down as the temperature decreases~\cite{stella2005optimization}, which is why we adopt for all methods the common logarithmic schedule of Eq.~\eqref{eq:log_schedule}, advancing by equal relative decrements of $\lambda$. SQA is computed at a temperature such that the classical dynamics would be practically frozen, yet it is able to maintain a large gap for most of its adiabatic path, before converging to the classical limit at the end of the annealing, $\lambda\to0$. As suggested by Ref.~\cite{fiorentino2026quantum}, the ability of SQA to equilibrate quickly even at low temperatures makes it a promising tool for phase diagram exploration of materials.

Finally, the bottom panels show the corresponding sequence of instantaneous ground-state densities $|\psi_{0}(x,\lambda)|^2$ along the schedule (color scale, $\lambda$), overlaid on the potential of Eq.~\eqref{eq:toy_potential}. For most of the annealing, the SA density stays concentrated over the two minima, while SQA and QA also occupy the region corresponding to a barrier. This is representative of the ability of quantum fluctuations to explore rare configurations that are almost prohibited classically~\cite{gregor2005minimization,fiorentino2026quantum}.

\subsection{Adiabatic analysis of denoising}\label{sec:noise_adiabatic}

\begin{figure*}[thb]
    \centering
    \includegraphics[width=0.95\textwidth]{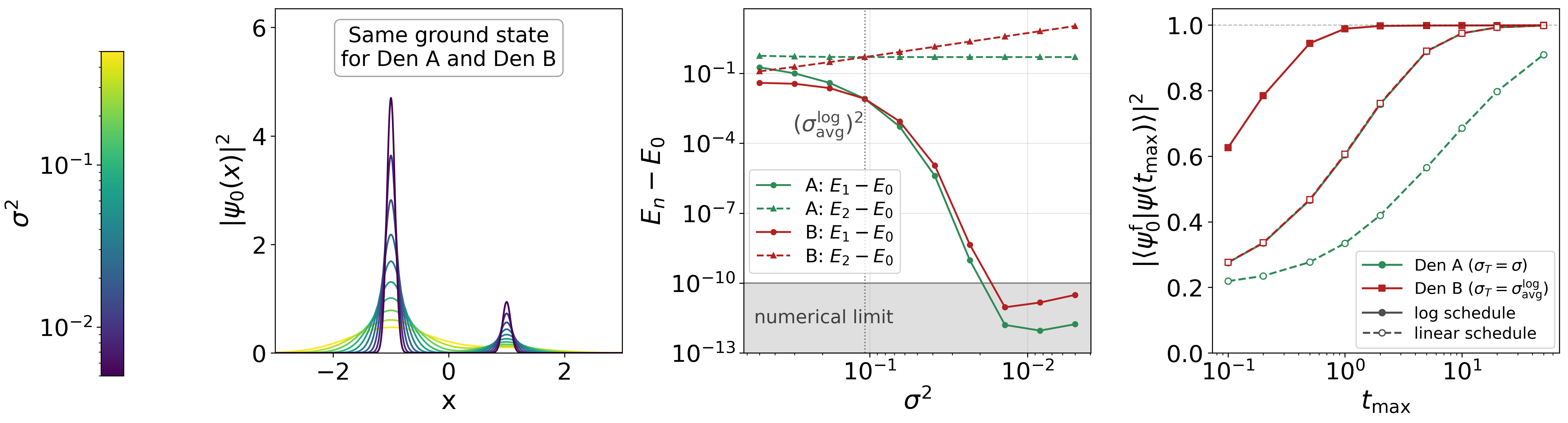}
    \caption{
    Comparison of the two denoising parametrizations, A and B, on a bimodal data distribution, Eq.~\eqref{eq:two_gaussian_density}.
In both cases the score is evaluated at the annealed noise level, $\sigma_V=\sigma$, and the two differ only in the kinetic width $\sigma_T$.
    Left: instantaneous ground-state densities $|\psi_{0}(x,\sigma)|^2$ along the schedule (color scale, $\sigma^2$), common to the two parametrizations [Eq.~\eqref{eq:H_den_factorized}].
    Middle: first two instantaneous gaps, $E_1-E_0$ (solid) and $E_2-E_0$ (dashed), as a function of the noise level $\sigma^2$ (log--log scale, $\sigma$ decreasing from left to right), for denoising A ($\sigma_T=\sigma$) and denoising B ($\sigma_T=\sigma_{\rm avg}^{\rm log}$, with $(\sigma_{\rm avg}^{\rm log})^2$ the average of $\sigma^2$ along the logarithmic schedule, marked by the vertical dotted line, chosen so that the two share the same average diffusion coefficient); the shaded area indicates the numerical resolution limit, as in Fig.~\ref{fig:summary_adiabatic}.
    Right: final adiabatic fidelity $|\langle\psi_{0}^{\rm f}|\psi(t_{\max})\rangle|^2$ as a function of the total annealing time $t_{\max}$, for the logarithmic schedule of Eq.~\eqref{eq:log_schedule} (solid) and for a schedule linear in $\sigma^2$ (dashed), all runs starting from the ground state at the initial noise level and being scored against the same final ground state; the curves of A (logarithmic) and B (linear) coincide only because of this choice of $\sigma_T$.
    At equal average diffusion coefficient, denoising B follows the adiabatic path more closely than denoising A, and for both parametrizations the logarithmic schedule outperforms the linear one.
    }
    \label{fig:gen_ai_DW}
\end{figure*}

Originating in the field of image reconstruction, denoising aims to transform a random image or configuration into a sample compatible with the original data distribution.
In our theoretical framework, this corresponds to adiabatically following the instantaneous density $\rho(x,\sigma)$ while progressively reducing the noise parameter $\sigma$.
To assess the denoising process in conditions comparable to the annealing protocols discussed above, we consider the simple case of a bimodal distribution in a one-dimensional space.
The noisy data distribution is then
\begin{align}
\rho(x,\sigma)
=
B_1
e^{-(x+d/2)^2/2\sigma^2}
+
B_2
e^{-(x-d/2)^2/2\sigma^2},
\label{eq:two_gaussian_density}
\end{align}
which defines the dimensionless denoising potential
$\Phi(x,\sigma)=-\log\rho(x,\sigma)$, where $d=2$ as in Eq.~\eqref{eq:toy_potential}, and $B_1=1$, $B_2=0.2$ (the overall normalization is irrelevant), so that the left data point is the more probable one, as is the global minimum of Eq.~\eqref{eq:toy_potential}.
Equivalently, one can introduce the energy-scale potential
$V_{\rm den}(x,\sigma_V,\sigma_T)=D_0(\sigma_T)\Phi(x,\sigma_V)$, which allows a direct comparison with the effective potentials used in the annealing cases.
For the two parametrizations of Sec.~\ref{sec:theory} this reads
\begin{align}
V_{\rm den}^{A}(x,\sigma)
=
\frac{\sigma^2}{2}
\Phi(x,\sigma),
\qquad
V_{\rm den}^{B}(x,\sigma_V)
=
\frac{\sigma_T^2}{2}
\Phi(x,\sigma_V),
\label{eq:V_den_AB}
\end{align}
with $\sigma_T$ constant in case B.

Figure~\ref{fig:gen_ai_DW} summarizes the resulting denoising Hamiltonian, Eq.~\eqref{eq:H_den_factorized}, along a schedule from $\sigma^2=0.5$ to $5\times10^{-3}$, comparing case A with case B at fixed $\sigma_T$.
Since $D_0$ only rescales the spectrum of Eq.~\eqref{eq:H_den_factorized}, comparing the two parametrizations at equal annealing time is meaningful only if they perform a comparable diffusive effort.
We therefore take $\sigma_T^2=(\sigma_{\rm avg}^{\rm log})^2=\langle\sigma^2\rangle$, the average of $\sigma^2$ along the logarithmic schedule, so that A and B share the same average diffusion coefficient: any other constant $\sigma_T$ would simply rescale the whole spectrum of B by the factor $\sigma_T^2/(\sigma_{\rm avg}^{\rm log})^2$, making the dynamics globally faster or slower, an effect which would likely be balanced by adjusting the time step in a commensurate way.

As in SQA, the denoising potential depends explicitly on the control parameter, $\sigma$. At large $\sigma$, Eq.~\eqref{eq:V_den_AB} is smoother and the barrier between the two data points/minima is smaller.
As anticipated in Sec.~\ref{sec:theory}, A and B share the same instantaneous eigenstates (left panel): as $\sigma^2\to0$, the potential sharpens around the two data points and the ground-state density localizes correspondingly on the two minima.
The two parametrizations differ only in the energy scale of their spectra (middle panel), and therefore in how efficiently a finite-time schedule can follow that common path of states (right panel).
Accordingly, the two curves of the middle panel are the same dimensionless gaps of $\hat h(\sigma)$, each rescaled by its own $D_0$: the extra $\sigma^2$ of case A tilts its curve, placing it above the case-B one at large $\sigma$ and below it over the second half of the schedule.
Irrespective of the parametrization, the inter-basin gap $E_1-E_0$ closes exponentially in $1/\sigma^2$ as $\sigma\to0$, so that, as in SA, the relative weight of the two peaks can relax only at the beginning of the schedule, while the gap is open.
In the rest of the schedule, the dynamics has to follow the contraction of each peak. This is controlled by the intra-well gap, $E_2-E_0\propto D_0/\sigma^2$, which is constant for denoising A and grows as $1/\sigma^2$ for denoising B, in agreement with the ordering of the final fidelities (right panel).
Since the width of the peaks decreases with $\sigma$, it is natural to reduce $\sigma$ by equal relative amounts per unit time, which justifies the logarithmic schedule in $\sigma$, Eq.~\eqref{eq:log_schedule} with $\lambda\to\sigma$, used here, and more generally the geometric noise schedules employed in score-based models~\cite{zeni_generative_2025,song2021scorebased}.
The right panel confirms this: with a schedule linear in $\sigma^2$, which spends most of the annealing time where the density is still broad, both parametrizations need much longer annealing times to reach the same fidelity.
In particular, at the same average diffusion coefficient, denoising B reaches a fidelity of $0.99$ more than an order of magnitude earlier in $t_{\max}$ than denoising A.
In other words, keeping $\sigma_T$ constant enlarges the energy scale of the Hamiltonian (or, equivalently, the time step of the dynamics) precisely in the late part of the schedule, where the vanishing $D_0(\sigma)$ of case A makes the relaxation prohibitively slow.
Overall, the shrinking $D_0(\sigma)$ of case A slows down the dynamics
in the late part of the schedule, as the decreasing temperature does for SA
on the physical double well (Fig.~\ref{fig:summary_adiabatic}), even though here
the potential is generated from a data density rather than from
an interatomic force field.
Complementary perspectives on the physics of generative diffusion
have emerged from statistical-mechanics analyses of its dynamical
regimes \cite{biroli_dynamical_2024} and from its interpretation
as an annealing process within the framework of entropic optimal
transport \cite{biroli_remarks_2026}.
Case B, on the other hand, shows that decoupling the two noise
levels is already sufficient to substantially improve the
adiabatic performance.

\subsection{Static and dynamical characterization of the score field: crystal reconstruction of silicon}
\label{sec:mattergen}
\begin{figure*}[!htb]
    \centering
    \includegraphics[width=0.9\textwidth]{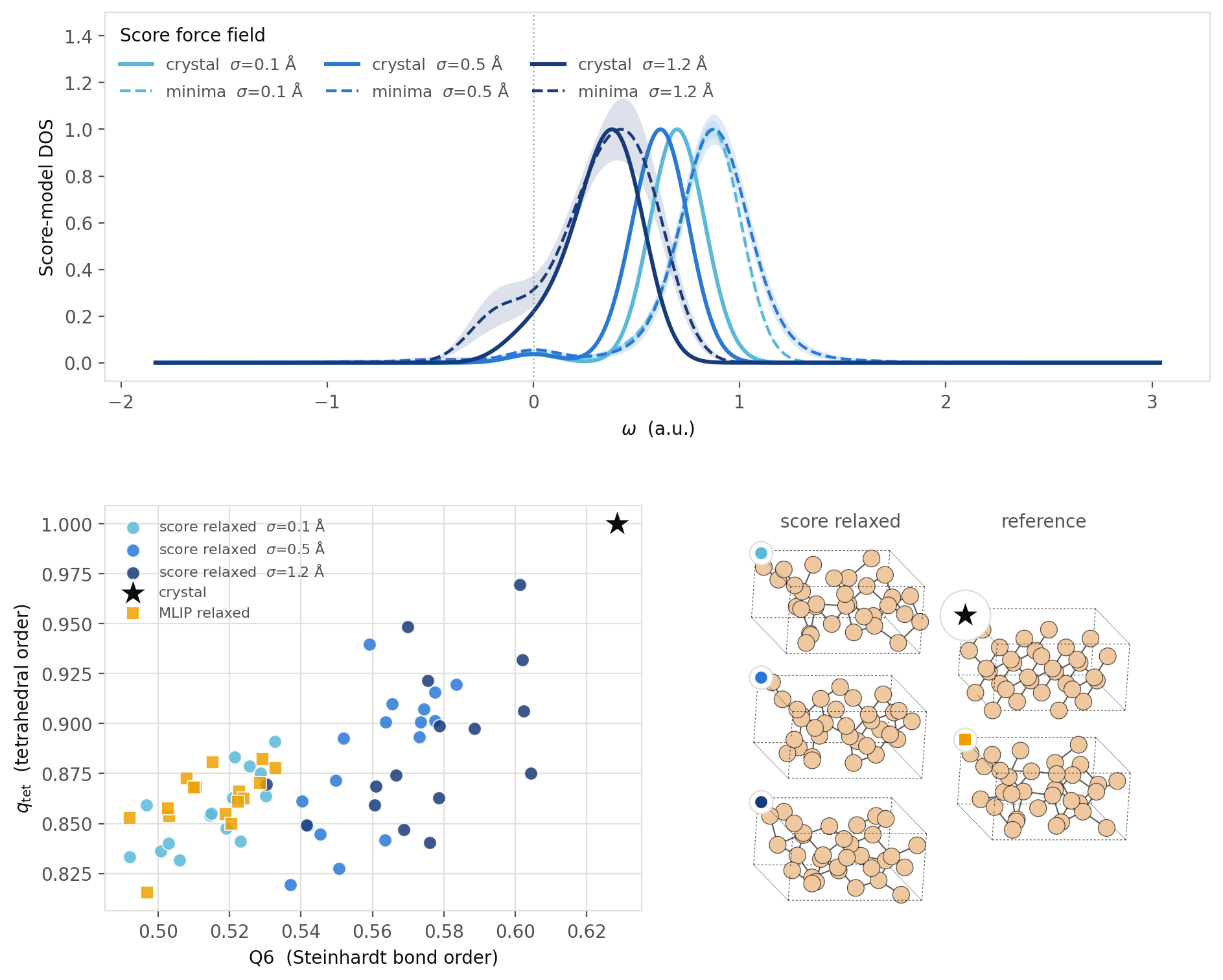}
    \caption{
    Landscape of the MatterGen score field compared with a physical (NEP) interatomic potential, for a glass-forming material (silicon).
    Top: density of states of $-\sigma^2J_{\rm S}$, with $J_{\rm S}$ the symmetric part of the score Jacobian (Appendix~\ref{app:nonconservative}), which is proportional to the effective Hessian of $V_{\rm den}^{A}$, plotted against the signed square root of the eigenvalues $\kappa$, $\omega=\mathrm{sign}(\kappa)\sqrt{|\kappa|}$, evaluated at the crystal structure (solid lines) and, on average, at sixteen glassy configurations relaxed with the score field (dashed lines, shaded band = spread over the sixteen configurations), for three noise levels $\sigma$.
    Bottom left: structural order parameters---Steinhardt bond order $Q_6$~\cite{steinhardt_bond-orientational_1983} and tetrahedral order $q_{\rm tet}$~\cite{chau_new_1998,errington_relationship_2001}---of the crystal (star), of the sixteen glassy configurations relaxed with NEP (orange squares) and with the MatterGen~\cite{zeni_generative_2025} score at the three noise levels (light blue to dark blue).
    Bottom right: representative atomic structures of each set.
    }
    \label{fig:summary_mattergen}
\end{figure*}

In this section we characterize the score field, using a physical MLIP (NEP) as a reference, at three complementary levels.
First, statically, by analyzing the local minima of the score field reached from the glassy minima of the physical potential. While the goal of denoising should be to transform noisy/disordered configurations into high-likelihood crystals, the presence of amorphous local minima could induce glassy dynamics, severely impacting the performance of the method, similarly to SA.
Second, dynamically, by measuring the diffusivity of the associated overdamped Langevin dynamics as a function of the control parameter of each method (the noise level $\sigma$ for denoising and the temperature $T$ for SA), which is the quantity that sets the pace at which either dynamics can explore the landscape, and which the mapping of Sec.~\ref{sec:theory} identifies, in parametrization A, through $D_0(\sigma)\propto\sigma^2 \leftrightarrow D_0(T)\propto k_{\rm B}T$.
Third, at the level of global optimization, by measuring the annealing time needed to consistently reconstruct a $32$-atom silicon crystal starting from amorphous configurations.
The first two probe the force field itself, statically and dynamically, while the third measures the end-to-end performance of the two annealing protocols they define, and is therefore where the two force fields are compared directly, as denoising versus SA.

For the first analysis, we characterize the local minima of the MatterGen score field~\cite{zeni_generative_2025} using as starting points the inherent structures of the pretrained NEP MLIP~\cite{fan_gpumd_2022}. The protocol has two steps. (i) After melting with NEP a $32$-atom supercell $[2,2,1]$ of the typical diamond (cubic) structure, we extract inherent configurations by relaxing with the same potential (``MLIP relaxed'' in Fig.~\ref{fig:summary_mattergen}); these NEP inherent structures are also the initial configurations of the annealing runs discussed below. (ii) The same structures are then relaxed further with the MatterGen score field (``score relaxed'' in Fig.~\ref{fig:summary_mattergen}). Since the latter is parameter-dependent, we perform the relaxation at different levels of $\sigma$: $\sigma=0.1, 0.5, 1.2$~\AA{}. For clarity, we report the noise in terms of a physical length $\sigma$, instead of using the internal auxiliary noise parameter $z$ of MatterGen: $\sigma(z)\propto \sigma_{\min}(\sigma_{\max}/\sigma_{\min})^z$ (see also Appendix~\ref{app:computational}). The relaxations are performed on $V_{\rm den}^{A}$, Eq.~\eqref{eq:V_den_AB}. Note that, at a given noise level $\sigma_V$ of the score, $V_{\rm den}^{A}$ and $V_{\rm den}^{B}$ differ only by the constant factor $\sigma_T^2/\sigma_V^2$, so that they have exactly the same stationary points: the structures discussed below are therefore the same for the two parametrizations, and only the scale of the Hessian eigenvalues changes. Additional details are given in Appendix~\ref{app:computational}.

The results are summarized in Fig.~\ref{fig:summary_mattergen}. The top panel shows the density of states of $-J_{\rm S}$, the symmetric part of the score Jacobian, at the located stationary points. These are proper phonons only where the non-conservative part of the score is negligible; in general, a spectrum without negative $\omega$ guarantees a stable point, whereas negative $\omega$ must be checked on the full Jacobian (Appendix~\ref{app:nonconservative}). The three zero modes are global translations, and the small negative tail at $\omega=0$ is due to the Gaussian smearing. At $\sigma=0.1$ and $0.5$~\AA{}, both the crystal and the glassy configurations are stable, apart from two configurations at $0.1$~\AA{} with one unstable mode each. At $\sigma=1.2$~\AA{} the spectral weight shifts toward negative $\omega$. The analysis with the full Jacobian confirms that the glassy configurations do have unstable modes, about $6\%$ of the total, whereas the negative $\omega$ of the crystal are an artifact: the crystal is stable at all noise levels.

The bottom-left panel characterizes these structures in terms of standard structural order parameters used for tetrahedral structures~\cite{steinhardt_bond-orientational_1983,chau_new_1998,errington_relationship_2001}: at low noise, the configurations relaxed with the score have a tetrahedral order similar to that of the NEP inherent structures from which they start. On the other hand, at intermediate and high noise, a relaxation with the score field, starting from the NEP inherent structures, is already sufficient to move the configurations away from the original glassy ones, toward a higher average tetrahedral order, although with a larger spread. None of these local relaxations reaches the crystal: a relaxation only reaches the nearest stationary point, and escaping the local minima is the task of the annealing protocols discussed below. An exception is an intermediate window of noise: at $\sigma=0.8$~\AA{} (not shown), $6$ of the $16$ relaxations reach the diamond structure directly, indicating that the score landscape can be smooth enough to remove most glassy minima while retaining a minimum at the crystal.

\begin{figure*}[!htb]
    \centering
    \includegraphics[width=0.9\textwidth]{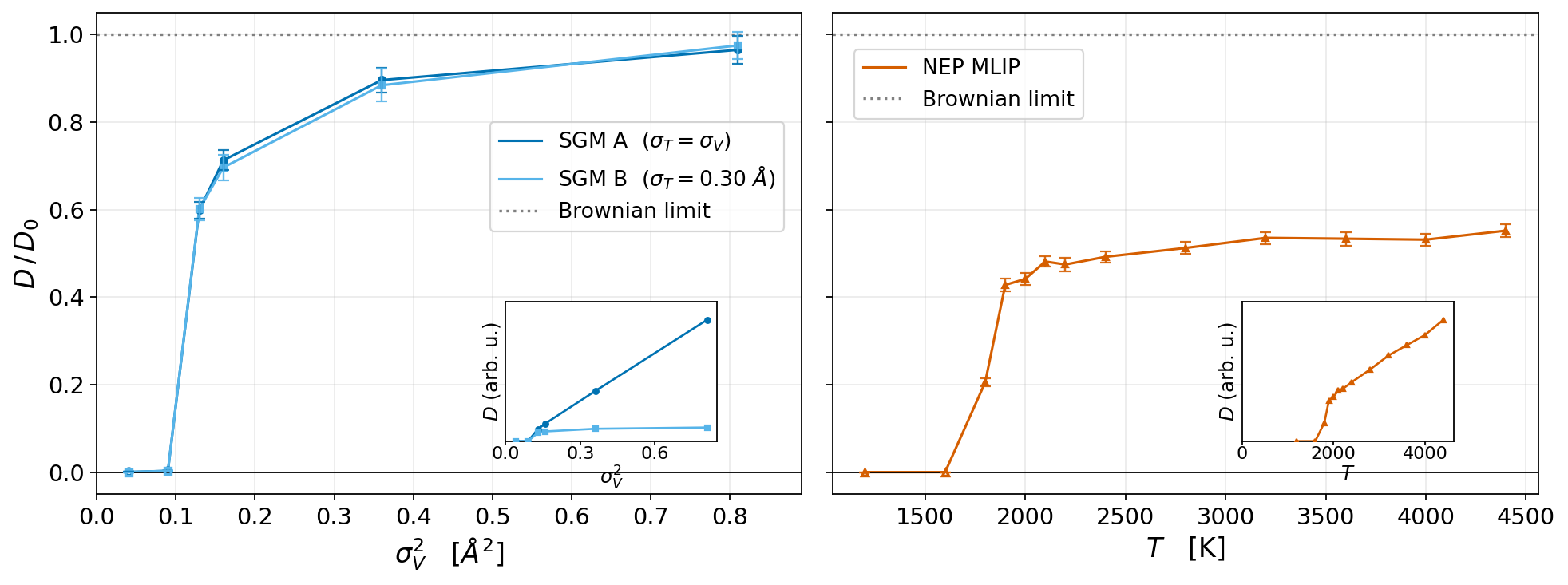}
    \caption{Diffusion coefficient of silicon normalized to its Brownian limit, comparing the score field and the physical MLIP landscape. Left: normalized diffusion coefficient for the score dynamics as a function of the score noise parameter $\sigma_V^2$, either with $\sigma_T=\sigma_V$ (SGM A) or with a constant $\sigma_T=0.30$~\AA{} (SGM B), as in the annealing runs of Fig.~\ref{fig:compare_anneal}; each point is a run at fixed $\sigma_V$, without annealing. Right: normalized diffusion coefficient for the MLIP dynamics as a function of temperature. All simulations are initialized from a crystalline silicon supercell containing $32$ atoms. Insets: diffusion coefficient $D$ in arbitrary units, as a function of $\sigma_{V}^2$ and temperature, respectively for the left and right panels. We obtain diffusion coefficients and their error bars ($3$ times the standard deviation) using cepstral analysis~\cite{ercole_sportran_2022}.}
    \label{fig:compare_diffusion}
\end{figure*}

The properties of the force field can be further characterized through a key dynamical quantity: the isotropic diffusion coefficient,
\[
D
=
\lim_{t\to\infty}
\frac{1}{2N N_d t}
\sum_{i=1}^{N}
\left\langle
|\mathbf r_i(t)-\mathbf r_i(0)|^2
\right\rangle,
\]
where $\mathbf r_i(t)$ is the unwrapped position of the $i$-th atom at time $t$, $N$ is the number of atoms, and $N_d=3$ is the number of spatial dimensions. In the Brownian limit, where the force field does not significantly hinder the dynamics, the measured diffusivity $D$ coincides with the Langevin diffusivity $D_0$. The ratio $D/D_0$ therefore measures how easily the system explores configuration space compared with Brownian diffusion, and provides a dynamical probe of the effective barriers separating local minima.

Figure~\ref{fig:compare_diffusion} shows $D/D_0$ for the score field and for the MLIP. In both cases, the dynamics exhibits a clear crossover from a nearly frozen regime, where diffusion is negligible, to a diffusive regime. For the physical MLIP landscape, this transition occurs between $1600$ and $1800$~K and corresponds to the onset of liquid-like motion. For the score field, the analogous crossover occurs between $\sigma_V=0.30$ and $0.36$~\AA{} ($\sigma_V^2\simeq0.09$ and $0.13$~\AA$^2$), showing that the exploration of the score landscape is controlled by the noise level at which the score is evaluated. As $\sigma_V$ increases, the score landscape becomes progressively smoother: $\rho_{\sigma_V}$ tends toward a single delocalized mode, $\Phi(\mathbf x,\sigma_V)=-\log\rho_{\sigma_V}$ loses its multi-basin structure, and the dynamics approaches the Brownian limit. The comparison between the two denoising parametrizations further supports the interpretation of Sec.~\ref{sec:theory}. Although cases A and B have different bare diffusivities, their normalized diffusivities collapse onto nearly the same curve when plotted as $D/D_0$. This indicates that the two choices mainly differ by an overall energy, or time, rescaling: at fixed $\sigma_V$, $V_{\rm den}^{A}$ and $V_{\rm den}^{B}$ have the same landscape shape and differ only by the factor $\sigma_T^2/\sigma_V^2$. Thus, $\sigma_V$ controls the ruggedness of the score landscape, whereas $D_0$, or equivalently $\sigma_T$, controls the pace at which that landscape is explored.

\begin{figure*}[!t]
    \centering
    \includegraphics[width=0.75\textwidth]{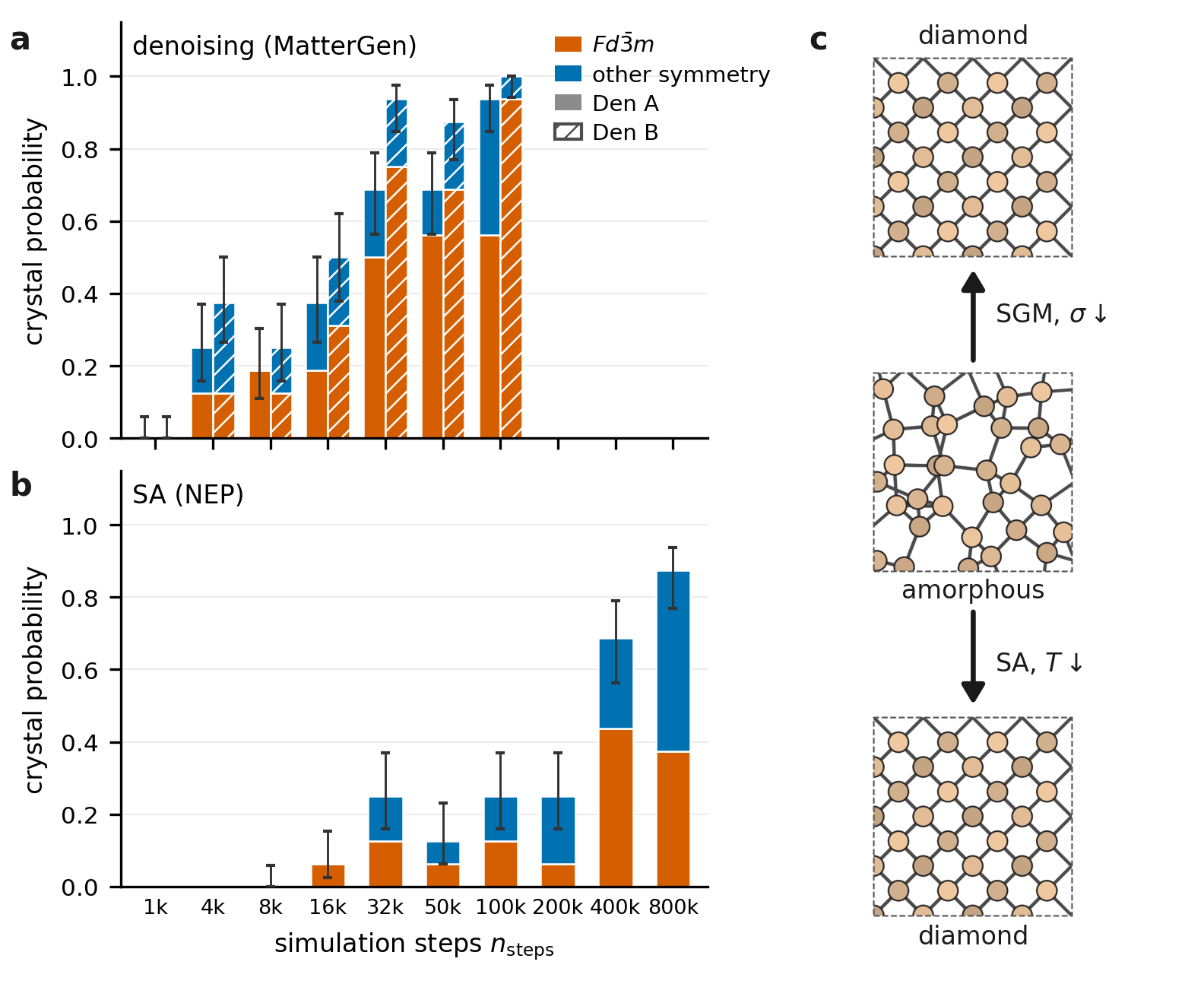}
    \caption{
    Crystal reconstruction of silicon from the same amorphous configurations with SGM denoising and with SA.
    (a,b) Crystal probability as a function of the number of simulation steps $n_{\rm steps}$, for SGM denoising with the MatterGen score field (a, annealed in $\sigma$; denoising A solid, denoising B hatched) and for SA with the NEP potential (b, annealed in $T$).
    Each bar collects sixteen independent amorphous $32$-atom configurations; the full height is the crystal probability, i.e., the probability that the relaxed structure has a space group other than the trivial $P1$, the lower (vermilion) segment the probability of recovering the target diamond structure $Fd\bar3m$, and the upper (blue) segment any other symmetry. The space group analysis is performed on the structures relaxed with the score field or NEP, respectively, with a symmetry tolerance of $0.3$~\AA{}; the results are unchanged down to $0.05$~\AA{}.
    Error bars are $68\%$ Wilson intervals on the total height.
    (c) Schematic of the task. The same amorphous configurations (middle, an NEP inherent structure) are annealed toward the diamond crystal either by SGM denoising with the score field (up, decreasing $\sigma$) or by SA with NEP (down, decreasing $T$). Structures are shown projected along the short [001] axis of the cell.
    }
    \label{fig:compare_anneal}
\end{figure*}

Having characterized the two force fields statically and dynamically, we finally compare them on the relevant task of reconstructing the silicon crystal.
Among the methods discussed in this work, denoising and SA are the most directly comparable: both are realized through overdamped Langevin dynamics along a logarithmic schedule, and differ essentially in the force field that drives them, the score for denoising and the MLIP for SA. Applying the two protocols to the same starting configurations therefore largely isolates the effect of the force field, as sketched in Fig.~\ref{fig:compare_anneal}(c): the same amorphous configuration is stochastically driven toward the diamond crystal either by the score field or by the MLIP.
As in the static analysis, we start from a set of amorphous configurations of a $32$-atom cell.
We then anneal each configuration with the two dynamics: denoising, in which $\sigma$ is reduced along the logarithmic schedule of Eq.~\eqref{eq:log_schedule} with $\lambda\to\sigma$, from $\sigma=1.0$~\AA{} to $\sigma=0.1$~\AA{}, and SA with NEP, in which $T$ is reduced along the same logarithmic schedule, with $\lambda\to k_{\rm B}T$, from $3000$~K to $300$~K.
In both cases the total number of steps $n_{\rm steps}$, defined below, plays the role of $t_{\max}$. Since a schedule that is geometric in $\sigma$ is also geometric in $\sigma^2$, the denoising schedule is also logarithmic in $\sigma^2$, the variable that corresponds to $k_{\rm B}T$ in parametrization A.
For denoising, both parametrizations of $D_0(\sigma)$, denoted as A and B, are considered; in B, $\sigma_T=0.30$~\AA{} is kept fixed.
Each run is followed by a local relaxation using the corresponding force field, namely the score field for denoising and the MLIP for SA.
After relaxation, each resulting structure is assigned a space group with spglib~\cite{togo_spglib_2024}.
Since the two dynamics do not share a common physical clock, we use the number of steps $n_{\rm steps}$, i.e.\ the number of force evaluations, as the common measure of annealing time.
Since the score and the MLIP forces have no common energy scale, the time step of each dynamics is chosen separately, so as to keep the integration stable without wasting force evaluations (Appendix~\ref{app:computational}).

Figure~\ref{fig:compare_anneal} shows the resulting crystal probability, which plays here the role of the adiabatic fidelity of Figs.~\ref{fig:summary_adiabatic} and~\ref{fig:gen_ai_DW}, as a function of $n_{\rm steps}$, split into the target diamond structure ($Fd\bar 3m$) and any other symmetry (space group other than $P1$).
Both methods behave as expected for an annealing protocol: the probability of reconstructing a crystal increases with $n_{\rm steps}$, up to statistical fluctuations, and neither method succeeds in the fast-quench limit.
The two curves are, however, offset by roughly an order of magnitude in $n_{\rm steps}$: the score-based dynamics reaches a given probability of reconstructing the crystal with about $8$--$12$ times fewer force evaluations than SA on the physical potential, and reaches a crystal probability of $0.94$ at $10^5$ steps, whereas SA requires $8\times10^5$ steps to reach a comparable value ($0.88$). These figures refer to the total crystal probability. If only the target diamond structure is considered, at $10^5$ steps denoising A and B recover it in $9$ and $15$ runs out of $16$, respectively, against $2$ out of $16$ for SA, which does not exceed $7$ out of $16$ even in the longest runs.
This behavior is consistent with the picture developed in Sec.~\ref{sec:theory}: the score is a force field defined by a data density already concentrated around ordered, low-energy structures, and therefore generates an effective landscape that is less rugged than the physical potential energy surface, where amorphous basins are genuine, deep minima that SA must escape thermally.
It is also consistent with Fig.~\ref{fig:summary_mattergen}, where a simple relaxation at intermediate noise is sufficient to move the structures away from the glassy physical minima and toward, on average, more tetrahedral configurations.

The faster convergence of denoising A compared with SA should therefore not be interpreted primarily as evidence of a superior exploration mechanism: both are based on overdamped Langevin dynamics with a comparable annealing schedule for the stochastic fluctuations.
Rather, the difference mainly reflects the landscape being explored, as anticipated in Sec.~\ref{sec:theory}.
Remarkably, the denoising-B parametrization, introduced and analyzed theoretically in Fig.~\ref{fig:gen_ai_DW}, also achieves strong convergence in the silicon reconstruction task.
This confirms that annealing the score landscape at an approximately fixed stochastic scale is a viable strategy beyond the one-dimensional model.

\section{Conclusions}
\label{sec:conclusions}

In this work, we developed a twofold perspective on classical and quantum annealing methods in computational physics and score-based denoising methods in generative artificial intelligence, and applied it to materials' structures.
First, we analyzed their exploration mechanisms within a common adiabatic framework.
Second, we compared the effective landscapes that guide the dynamics, distinguishing physical force fields derived from the Born--Oppenheimer potential from data-driven pseudo-force fields encoded in the score.

The unifying framework builds on the well-known mathematical connection between overdamped Langevin dynamics, the Fokker--Planck equation, and the imaginary-time \schro\ equation~\cite{stella2005optimization,song2021scorebased}.
Within this representation, SA, SQA, and score-based denoising can be associated with an effective Hamiltonian, while QA is already formulated in terms of a time-dependent quantum Hamiltonian.
This makes explicit a common adiabatic structure: in each case, a control parameter is varied so as to transform an initially broad distribution into one concentrated near low-energy or high-probability configurations.
The reconstruction simulations of Fig.~\ref{fig:compare_anneal} support this interpretation at the materials level, showing that both SA and denoising behave as annealing protocols: neither succeeds in the fast-quench limit, while the probability of reconstructing crystalline order increases with the length of the simulation.

This Hamiltonian viewpoint has practical consequences.
It provides a controlled and insightful way to design annealing schedules, and to test different parametrizations of $D_0(\sigma)$ in the case of denoising, on illustrative problems before moving to realistic materials simulations.
At the same time, the spectral analysis captures qualitative features that extend beyond the specific benchmark.
For example, the low-temperature analysis of SA in Appendix~\ref{app:degeneracy} reveals the collapse of the inter-basin spectral gap associated with metastable minima, while the late stage of QA is limited by its universal harmonic regime~\cite{stella2005optimization}, discussed in Appendix~\ref{app:QA_har_pitfall}, where the local excitation gap closes as the effective quantum delocalization is removed.
Thus, the adiabatic spectrum is both a diagnostic for schedule design and a theoretical tool to understand when different methods become inefficient.

The same framework also clarifies a subtle point that is relevant both for the field of quantum annealing~\cite{kadowaki1998quantum,farhi2000quantum,inack_simulated_2015,fiorentino2026quantum} and for the study of approximate quantum dynamics~\cite{craig_quantum_2004,perez_comparative_2009,habershon_ring-polymer_2013}.
QA is governed by a genuine time-dependent quantum Hamiltonian and, even in imaginary time, its adiabatic behavior is controlled by the spectral properties of that Hamiltonian, whereas SQA is an effective classical stochastic dynamics designed to reproduce the instantaneous quantum equilibrium density.
Consequently, the spectral gap controlling QA dynamics is not, in general, the same as the gap of the Fokker--Planck Hamiltonian associated with SQA, which instead measures relaxation toward the quantum Boltzmann density.
Similarly, comparing the SA and SQA effective Hamiltonians at the same fixed temperature highlights the dynamical difference between sampling the classical and the quantum Boltzmann distributions within the same overdamped stochastic framework.
This spectral viewpoint may therefore provide a useful diagnostic for path-integral-based dynamical approximations and effective Feynman--Hibbs-like potentials~\cite{feynman1966quantum}, while remaining distinct from a proof of equivalence with coherent quantum evolution.

After this analysis of the exploration mechanism, we turn to the second part of the comparison: the properties of the guiding force field.
This question is particularly relevant given the rapid development of generative models and machine-learning interatomic potentials in condensed matter and materials science.
For SA, QA, and SQA, the force field is a physical interatomic potential that can be obtained from first principles.
For denoising, it is learned from data and encoded in the score.
Our comparison between the MatterGen score field and the  NEP MLIP for silicon highlights both similarities and differences between SA and denoising.
At the dynamical level, both methods are based on overdamped Langevin dynamics and display analogous diffusion crossovers as the annealing parameter is varied, as shown in Fig.~\ref{fig:compare_diffusion}.
This similarity is especially transparent for denoising A, where the score noise level also sets the Langevin diffusivity, in direct analogy with the temperature in SA.
At the landscape level, however, Fig.~\ref{fig:summary_mattergen} shows that the geometrical properties and stability of the local minima can differ substantially between the score field and the physical potential.
Moreover, while the Born--Oppenheimer landscape is fixed during the anneal, the score landscape depends explicitly on the noise parameter $\sigma$.

These results suggest that the advantage of denoising should not be attributed mainly to the exploration mechanism, which resembles SA.
Indeed, a crucial part of its performance comes from the data-driven landscape itself: the score encodes features of the target distribution that are not directly represented by the Born--Oppenheimer potential and may smooth or reshape the barriers that hinder physical annealing.
This perspective opens the possibility of hybrid strategies in which the most suitable landscape is combined with the most effective exploration method.
In this sense, score fields, physical interatomic potentials, and annealing dynamics should not be viewed only as competing alternatives, but also as complementary ingredients for designing more efficient structure-search protocols.

\begin{acknowledgments}
The authors are grateful to S. Baroni, S. Sch\"aren, A. Carta, and L. Voj\'{a}\v{c}ek for insightful discussions. This research was supported
by the NCCR MARVEL, a National Centre of Competence in Research, funded by the Swiss National Science Foundation (grant number 205602). 
This work was supported by a grant from the Swiss National Supercomputing Centre (CSCS) under project ID lp18 on Alps.
We further acknowledge access to Alps at CSCS under MARVEL's share with project ID mr33.
E.D. acknowledges support  by
the Midwest Integrated Center for Computational Materials (MICCoM) as part of the Computational Materials
Sciences Program funded by the U.S. Department of Energy.
\end{acknowledgments}

\section*{Author contributions}
A.F. conceived the original idea.
A.F., N.M., and T.R. devised the research plan.
A.F., T.R., and F.M. wrote the necessary code and performed the simulations.
All authors discussed the results and contributed to the writing of the manuscript.

\section*{Code and data availability}
The codes that support the relevant results within this paper are publicly available from the respective developers' repositories. 
 Analysis scripts and templates are available on the Materials Cloud platform~\cite{talirz2020materials}. See DOI:[to be included when available].

\section*{Conflicts of interest}
The authors declare no competing interests.

\appendix

\section{Details of the Fokker--Planck mapping}
\label{app:FP_mapping}

For completeness, we give the derivation of Eq.~\eqref{eq:FP_Hamiltonian}.
In terms of $\Phi=-\log\rho_{\rm eq}=U/D_0$, the Fokker--Planck equation, Eq.~\eqref{eq: FP}, reads
\begin{align}
\partial_t \rho
=
D_0(t)\nabla\cdot
\left[
\nabla \rho
+
\rho\nabla\Phi(\mathbf x,t)
\right],
\label{eq:appendix_FPE}
\end{align}
and, using the transformation
\[
\rho(\mathbf x,t)=e^{-\Phi(\mathbf x,t)/2}\psi(\mathbf x,t),
\]
one obtains
\begin{align}
-\partial_t\psi
=&
\left[
-D_0(t)\nabla^2
+
\frac{D_0(t)}{4}|\nabla\Phi|^2
\right.
\nonumber\\
&\left.
-
\frac{D_0(t)}{2}\nabla^2\Phi
-
\frac{1}{2}\partial_t\Phi
\right]\psi.
\label{eq:appendix_H_time_dependent}
\end{align}
The final term is absent when $\Phi$ is time-independent.
For annealing protocols, where $\Phi=\Phi(\mathbf x,\lambda(t))$, it becomes
$-\dot\lambda\,\partial_\lambda\Phi/2$.
The operator in brackets is the full generator $\hat{\mathcal H}_{\rm FP}=\hat H_{\rm FP}(\lambda)-\frac{1}{2}\dot\lambda\,\partial_\lambda\Phi$ of Eq.~\eqref{eq:FP_Hamiltonian}.
The rate term does not enter the instantaneous spectrum of $\hat H_{\rm FP}(\lambda)$ analyzed in the main text, but its effect on the dynamics is of the same order as the non-adiabatic coupling.
To see this, we expand the state on the instantaneous eigenstates of $\hat H_{\rm FP}$, $\psi(t)=\sum_j c_j(t)|j(\lambda(t))\rangle$, with $E_0=0$, and project Eq.~\eqref{eq:appendix_H_time_dependent} onto $\langle k|$, $k\neq0$.
For a state close to the ground state, $c_0\simeq1$, this gives
\begin{align}
\dot c_k
\simeq
-E_k c_k
-\dot\lambda
\left[
\langle k|\partial_\lambda 0\rangle
-\frac{1}{2}\langle k|\partial_\lambda\Phi|0\rangle
\right].
\label{eq:appendix_ck}
\end{align}
The first term in the brackets is the usual non-adiabatic coupling, $\langle k|\partial_\lambda 0\rangle=\langle k|\partial_\lambda\hat H_{\rm FP}|0\rangle/(E_0-E_k)$, which leads to Eq.~\eqref{eq:adiabatic_condition}; the second one comes from the rate term.
Since the ground state is known exactly, $\psi_0\propto e^{-\Phi/2}$, its derivative is $\partial_\lambda\psi_0=-\frac{1}{2}(\partial_\lambda\Phi)\psi_0-(\partial_\lambda\ln\mathcal N)\,\psi_0$, with $\mathcal N$ the normalization, so that, for $k\neq0$,
\begin{align}
\langle k|\partial_\lambda 0\rangle
=
-\frac{1}{2}\langle k|\partial_\lambda\Phi|0\rangle.
\end{align}
The two terms in Eq.~\eqref{eq:appendix_ck} are therefore equal: the rate term doubles the non-adiabatic coupling.
The adiabatic condition of the full Fokker--Planck dynamics, generated by $\hat{\mathcal H}_{\rm FP}$, is thus Eq.~\eqref{eq:adiabatic_condition} with $\hat H_{\rm QA}\to\hat H_{\rm FP}$ and an extra factor of two on the left-hand side.
The same factor is implicit in the bound on the lag of Ref.~\cite{halmos_score_2026}, which is written in terms of $\partial_t\log\rho_{\rm eq}=-\partial_t\Phi$, whose norm is twice that of $\partial_t\psi_0$.
Near convergence, $c_k\simeq-2\dot\lambda\langle k|\partial_\lambda0\rangle/E_k$, and the infidelity $1-F\simeq\sum_{k\neq0}|c_k|^2$, with $F$ the adiabatic fidelity of Sec.~\ref{sec:double_well}, is four times larger than without the rate term.

\begin{figure}[!ht]
    \centering
    \includegraphics[width=\columnwidth]{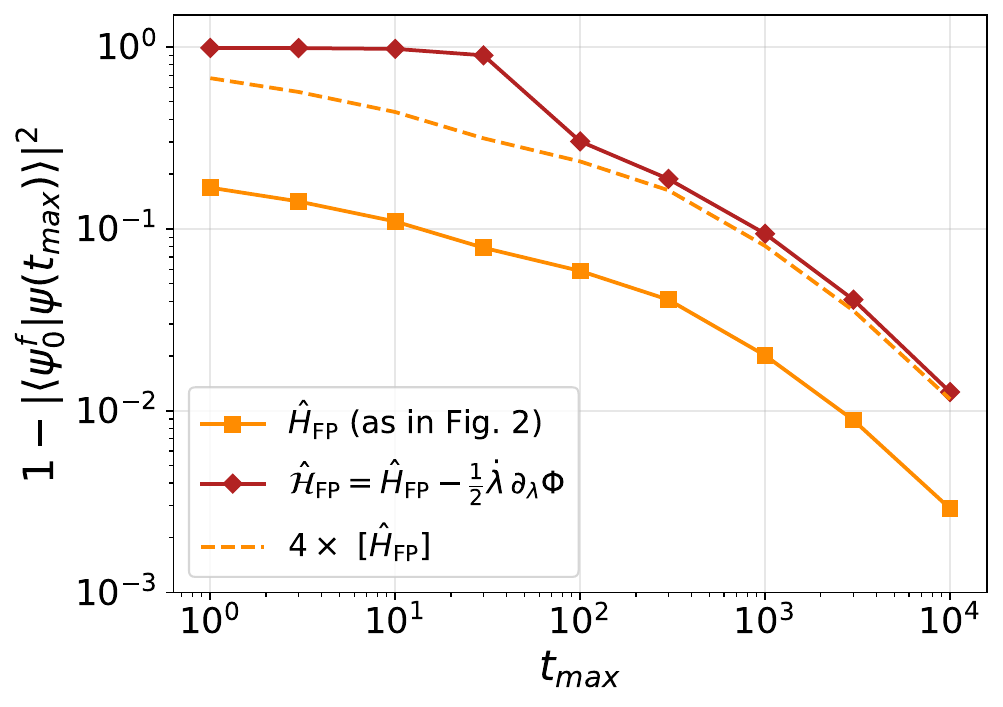}
    \caption{Effect of the rate term on SA. Infidelity $1-F$ as a function of the total annealing time $t_{\max}$ on the double well of Eq.~\eqref{eq:toy_potential}, for the logarithmic schedule $k_{\rm B}T=0.25\to0.1$, propagated with $\hat H_{\rm FP}(\lambda)$ alone, as in Fig.~\ref{fig:summary_adiabatic} (squares), and with the full Fokker--Planck generator $\hat{\mathcal H}_{\rm FP}=\hat H_{\rm FP}(\lambda)-\frac{1}{2}\dot\lambda\,\partial_\lambda\Phi$ (diamonds). Dashed line: four times the former, the leading-order prediction for the latter.}
    \label{fig:sa_fp_exact}
\end{figure}

Figure~\ref{fig:sa_fp_exact} tests this prediction for SA on the double well of Sec.~\ref{sec:double_well}.
For the logarithmic schedule of Eq.~\eqref{eq:log_schedule}, the rate term is known analytically, $-\frac{1}{2}\partial_t\Phi=V\ln(T_{\rm f}/T_{\rm i})/(2t_{\max}k_{\rm B}T(t))$.
We propagate SA with and without it, starting from the exact initial ground state $e^{-V/2k_{\rm B}T_{\rm i}}$, with the same imaginary-time evolution as in Fig.~\ref{fig:summary_adiabatic} (Appendix~\ref{app:computational}).
We use a narrower temperature range than in Fig.~\ref{fig:summary_adiabatic}, $k_{\rm B}T=0.25\to0.1$, so that SA approaches unit fidelity at an affordable computational cost: the final inter-basin gap, $E_1-E_0\simeq2\times10^{-4}$, is several orders of magnitude larger than at the end of the schedule of Fig.~\ref{fig:summary_adiabatic}, where SA freezes.
Near convergence, the rate term increases $1-F$ by a nearly constant factor, which approaches the leading-order value of four as $t_{\max}$ grows (dashed line).
The two curves thus differ by a prefactor, while their dependence on $t_{\max}$, controlled by the spectral gap, is the same.
At shorter times, the full dynamics stays far from the ground state, and the perturbative argument no longer applies.

\section{Computational details}
\label{app:computational}

For the one-dimensional Hamiltonians, the spectra are obtained by exact diagonalization, while the imaginary-time adiabatic evolution is performed using a symmetric Trotter splitting,
\begin{align}
    \psi(t+\delta t)
    \approx
    e^{-\delta t \hat V/2}
    e^{-\delta t \hat K}
    e^{-\delta t \hat V/2}
    \psi(t).
\end{align}
Exact diagonalization is implemented in real space using a five-point finite-difference approximation for the Laplacian.
For the imaginary-time propagation, fast Fourier transforms (FFTs) are used to switch between real and reciprocal space, allowing the exponentials of the potential and kinetic operators to be applied efficiently in their diagonal representations.
Since imaginary-time evolution is not unitary, the wavefunction is normalized periodically during the propagation.
The time step $\delta t$ and the grid spacing are chosen after careful convergence tests. The double well of Eq.~\eqref{eq:toy_potential} is solved on $x\in[-6,6]$ ($[-12,12]$ for the SA evolution, whose initial density is broad) and the bimodal distribution of Eq.~\eqref{eq:two_gaussian_density} on $[-5,5]$. The effective potential is interpolated linearly in time between the nodes of the schedule; the SA runs of Fig.~\ref{fig:summary_adiabatic} and the denoising runs of Fig.~\ref{fig:gen_ai_DW} require a dense set of nodes ($1600$ and $5000$, respectively), because a coarse interpolation distorts the instantaneous equilibrium and biases the relative weight of the basins.
For the SA runs of Fig.~\ref{fig:sa_fp_exact}, which approach unit fidelity, we use a smaller time step, $\delta t=6.25\times10^{-5}$, on a grid of $4000$ points, to remove the time-step error that becomes visible as $1-F\to0$. These runs agree within a few percent in $1-F$ with a direct Crank--Nicolson propagation of $\rho$.
The SA spectra require the densest grids at low temperature; there we use an eigensolver specifically designed for banded matrices, which exploits the pentadiagonal structure of the finite-difference Hamiltonian, on grids of up to $6\times10^4$ points. As a check of the numerical error, we use the ground-state energy of $\hat H_{\rm FP}$, which is exactly zero analytically: its computed value, $|E_0|\lesssim2\times10^{-9}$, sets the resolution limit shown in Fig.~\ref{fig:summary_adiabatic}. At the highest temperatures of the SA schedule ($k_{\rm B}T\gtrsim0.2$) the density reaches the boundaries of the box, which increase the gap shown in the figure; this does not affect its collapse at low temperature.

For the exploration of the MLIP energy landscape and SGM score fields, the forces are computed through the Python interfaces of the original codes, namely the MatterGen model retrained on the atomic positions only~\cite{zeni_generative_2025,reents2026score} and NEP~\cite{fan_gpumd_2022}, respectively. The cell and the chemical composition are kept fixed in all simulations.
Both overdamped Langevin dynamics are integrated with the Euler--Maruyama scheme, with a dimensionless step $h=0.04$ for the score and $\delta t=5$~fs with friction rate $\gamma=0.1$~fs$^{-1}$ for NEP, i.e., mobility $\mu=1/(m_{\rm Si}\gamma)$ in Eq.~\eqref{eq:overdamped_langevin}, with $m_{\rm Si}$ the mass of silicon. These values follow from tests over almost an order of magnitude in step size ($h=0.02$--$0.16$, $\delta t=1.25$--$10$~fs) on the configurations of Fig.~\ref{fig:compare_anneal}: beyond a certain step size the reconstruction performance degrades, which we attribute to unstable dynamics, while smaller steps increase the cost without changing the outcome. In both cases the chosen step lies about a factor of two below the most efficient one, so that the comparison of force evaluations favors neither method. For denoising B, the effective step $h\,\sigma_T^2/\sigma_V^2$ increases as $\sigma_V$ decreases, up to $9h$ at $\sigma_V=0.1$~\AA{}. The integration remains stable: the product of this step and the largest eigenvalue of $-\sigma_V^2J$ is about $0.4$ at most, well below the stability limit of $2$. The diffusion coefficients of Fig.~\ref{fig:compare_diffusion} are computed with smaller steps, $h=0.02$ and $\delta t=1$~fs, and after removing the motion of the center of mass.
MatterGen usually parametrizes the noise level through an auxiliary variable.
For clarity, however, the results in this manuscript are reported directly as a function of the corresponding noise scale,
\[
\sigma(z)=\left(\frac{\Omega}{N}\right)^{1/3}\sigma_{\min}\left(\frac{\sigma_{\max}}{\sigma_{\min}}\right)^z,
\]
where \(z\) is the internal noise parameter, $\sigma_{\min},\sigma_{\max}$ are in fractional coordinates, $\Omega$ is the volume, and $N$ is the number of atoms. The noise is isotropic in fractional coordinates, so that for our $[2,2,1]$ supercell $\sigma$ is the geometric mean of the Cartesian widths along the three cell vectors. Therefore, the standard linear schedule of the code, defined through $z\in(0,1]$, is actually the logarithmic schedule of Eq.~\eqref{eq:log_schedule} in our parametrization, with $\lambda\to\sigma$ and $z$ decreasing linearly in time.

Finally, Chemiscope~\cite{chorna_chemiscope_2026} is used for visualization.

\section{Non-conservativity of the score}
\label{app:nonconservative}

MatterGen predicts the score directly as a vector field, so its Jacobian $J=\partial\mathbf s/\partial\mathbf x$ need not be symmetric; for a conservative field, $J=-\nabla\nabla\Phi$ would be minus the Hessian of the score potential of Eq.~\eqref{eq:score_potential}, and thus symmetric. Following Ref.~\cite{bigi_dark_2025}, we quantify the deviation from a conservative field by $\Lambda=\|J_{\rm A}\|_F/\|J\|_F$, with $J_{\rm A}=(J-J^{\mathsf T})/2$, so that $\Lambda=0$ for a conservative field and $\Lambda\to1$ for a purely rotational one. $J$ is computed exactly by automatic differentiation through the network. Score, noise, and Jacobian are all expressed in fractional coordinates, in which the exact score is the gradient of $\log\rho_\sigma$, so that the shape of the cell does not introduce a spurious antisymmetric part. Table~\ref{tab:nonconservative} shows that the score is markedly non-conservative, whereas NEP gives $\Lambda<10^{-7}$, i.e.\ zero to numerical precision. For this reason, the spectra of Fig.~\ref{fig:summary_mattergen} are computed from $-J_{\rm S}$, with $J_{\rm S}=(J+J^{\mathsf T})/2$ the symmetric part of $J$, so that stable modes have positive eigenvalues; there, $J$ is obtained by central finite differences of the score with step $0.2\,\sigma$, and projected onto the subspace orthogonal to global translations. Since $\mathrm{Re}\,(\mathbf z^\dagger J\mathbf z)=\mathbf z^\dagger J_{\rm S}\mathbf z$ for any vector $\mathbf z$, the real parts of the eigenvalues of $-J$ are bounded from below by the lowest eigenvalue of $-J_{\rm S}$ (Bendixson's theorem). A non-negative spectrum of $-J_{\rm S}$ thus implies linear stability, whereas a negative eigenvalue of $-J_{\rm S}$ need not correspond to an unstable mode of $-J$, nor does their number bound the number of unstable modes. The unstable modes quoted in the main text are therefore counted on the eigenvalues of the full $-J$.
\begin{table}[h]
\caption{Non-conservativity $\Lambda=\|J_{\rm A}\|_F/\|J\|_F$ of the MatterGen score for the crystal and for the sixteen amorphous configurations relaxed with the score at the same $\sigma$ (mean $\pm$ standard deviation).}
\label{tab:nonconservative}
\begin{ruledtabular}
\begin{tabular}{ccc}
$\sigma$ (\AA) & crystal & amorphous \\
\hline
0.1 & 0.06 & $0.18\pm0.03$ \\
0.5 & 0.14 & $0.40\pm0.05$ \\
1.2 & 0.40 & $0.42\pm0.02$ \\
1.5 & 0.46 & $0.39\pm0.01$ \\
\end{tabular}
\end{ruledtabular}
\end{table}

\section{Low-temperature quasi-degeneracy in simulated annealing}
\label{app:degeneracy}

It is well known that sufficiently fast annealing can fail to reach the lowest-energy crystalline structure and may instead produce a disordered, glassy configuration.
Indeed, melt--quench protocols, in which a system is first melted and then rapidly cooled, are widely used to generate glasses both experimentally and in simulations.
Classical SA can be interpreted in the same way: once the temperature falls below the glass-transition region, the dynamics becomes trapped for extremely long times in one of the nearby metastable basins.

\begin{figure}[!ht]
    \centering
    \includegraphics[width=\columnwidth]{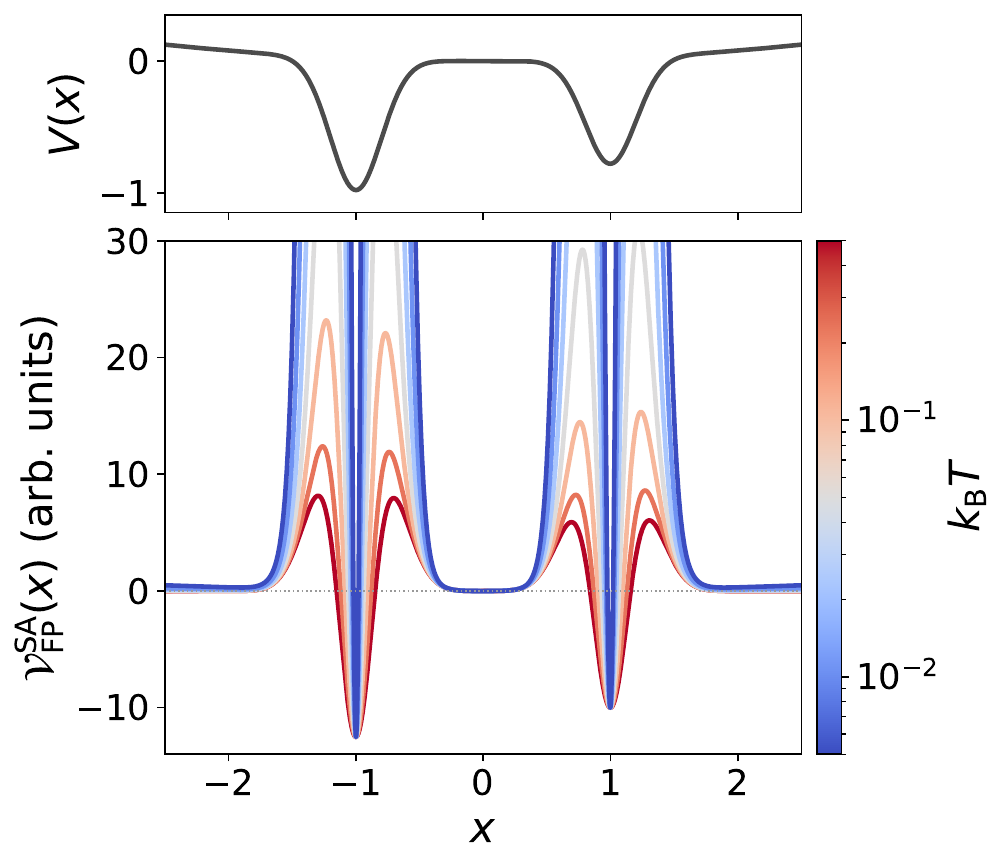}
    \caption{Fokker--Planck potential of SA, Eq.~\eqref{eq:Veff_SA_degeneracy} with $\mu=1$ (bottom), for the double well of Eq.~\eqref{eq:toy_potential} (top), at temperatures along the schedule of Fig.~\ref{fig:summary_adiabatic} (color scale). The dotted line marks zero, the energy of the local ground state of both wells in the harmonic approximation. The vertical axis is cut: at low temperature the barriers extend far beyond the range shown.}
    \label{fig:vfp_sa}
\end{figure}

\begin{figure*}[!t]
  \centering
  \includegraphics[width=\linewidth]{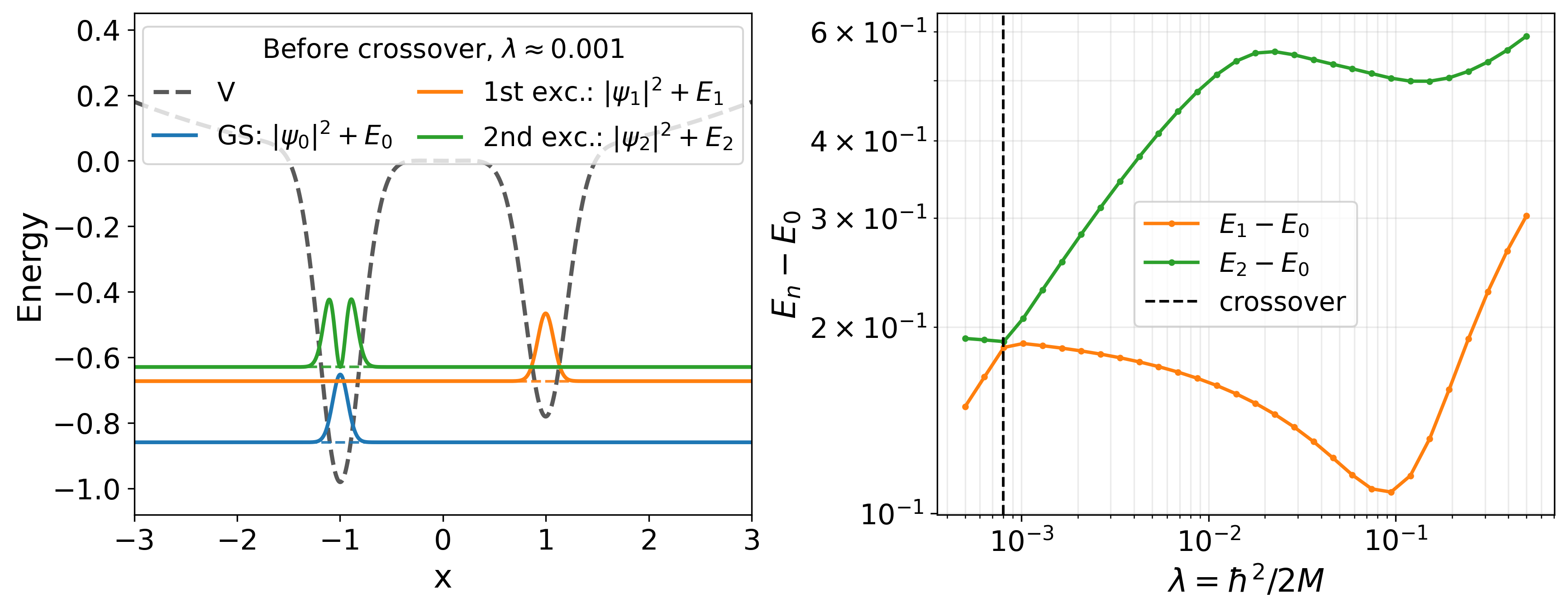}
  \caption{
  Spectral analysis of QA along the annealing schedule for the asymmetric double-well model.
  Left: potential $V(x)$ (dashed) together with the ground-state, first-excited, and second-excited densities, in arbitrary units, for an annealing value before the crossover, $\lambda\approx0.001$, each shifted to its corresponding energy level.
  Right: low-lying spectral gaps $E_1-E_0$ and $E_2-E_0$ as functions of the annealing parameter $\lambda$, with a vertical guide line marking the crossover region between the two low-lying excited-state branches.
  }
  \label{fig:qa_gap_analysis}
\end{figure*}

In this appendix we reinterpret this limitation within the Fokker--Planck Hamiltonian framework introduced in the main text.
For SA, the overdamped Langevin dynamics can be written as
\[
\dot{\mathbf x}
=
-\mu\nabla V_{\rm BO}(\mathbf x)
+
\sqrt{2D_0}\,\boldsymbol\epsilon(t),
\]
with
\[
\langle \epsilon_{i}(t)\epsilon_{j}(t')\rangle
=
\delta_{ij}\delta(t-t'),
\qquad
D_0=\frac{\mu}{\beta}.
\]
The instantaneous equilibrium density is the classical Boltzmann distribution,
\[
\rho_{\rm eq}^{\rm SA}(\mathbf x;\beta)
\propto
e^{-\beta V_{\rm BO}(\mathbf x)}.
\]
Thus
\[
\Phi_{\rm SA}(\mathbf x;\beta)
=
-\log\rho_{\rm eq}^{\rm SA}(\mathbf x;\beta)
=
\beta V_{\rm BO}(\mathbf x)
\]
up to an irrelevant additive constant.
The associated Fokker--Planck Hamiltonian is
\[
\hat H_{\rm FP}^{\rm SA}
=
-D_0\nabla^2
+
\mathcal V_{\rm FP}^{\rm SA}(\mathbf x;\beta),
\]
with
\begin{align}
\mathcal V_{\rm FP}^{\rm SA}(\mathbf x;\beta)
&=
\frac{D_0}{4}
|\nabla\Phi_{\rm SA}|^2
-
\frac{D_0}{2}
\nabla^2\Phi_{\rm SA}
\nonumber\\
&=
\mu
\left[
\frac{\beta}{4}
|\nabla V_{\rm BO}(\mathbf x)|^2
-
\frac{1}{2}
\nabla^2 V_{\rm BO}(\mathbf x)
\right].
\label{eq:Veff_SA_degeneracy}
\end{align}
At low temperature, the first term in Eq.~\eqref{eq:Veff_SA_degeneracy} dominates almost everywhere.
It is non-negative and vanishes at the stationary points of the physical potential.
Figure~\ref{fig:vfp_sa} shows this for the double well of Sec.~\ref{sec:double_well}: as \(T\) decreases, increasingly high barriers grow on both sides of each minimum, leaving a narrow well around it.
As a result, the effective Hamiltonian develops low-energy states localized around the minima of \(V_{\rm BO}\).

Let \(\mathbf x_a\) be one local minimum of \(V_{\rm BO}\), and expand the physical potential harmonically around it,
\[
V_{\rm BO}(\mathbf x_a+\mathbf u)
\simeq
V_a
+
\frac{1}{2}
\sum_{ij}
K^{(a)}_{ij}u_i u_j,
\]
where \(K^{(a)}\) is the Hessian at the minimum.
Since the effective potential depends on derivatives of \(V_{\rm BO}\), the constant value \(V_a\) does not enter the local harmonic Hamiltonian.
Using \(\nabla V_{\rm BO}=K^{(a)}\mathbf u\) and \(\nabla^2V_{\rm BO}=\mathrm{Tr}\,K^{(a)}\), one obtains
\begin{align}
\mathcal V_{\rm FP}^{\rm SA}(\mathbf x_a+\mathbf u;\beta)
\simeq
\mu
\left[
\frac{\beta}{4}
\mathbf u^\mathsf{T}
\left(K^{(a)}\right)^2
\mathbf u
-
\frac{1}{2}
\mathrm{Tr}\,K^{(a)}
\right].
\label{eq:Veff_harmonic_basin}
\end{align}
Diagonalizing the Hessian,
\(K^{(a)}\mathbf e_{n}^{(a)}=\kappa_{n}^{(a)}\mathbf e_{n}^{(a)}\),
and introducing the corresponding normal coordinates \(X_{n}\), the local Fokker--Planck Hamiltonian becomes
\begin{align}
\hat H_{{\rm FP},a}^{\rm SA}
=
\sum_{n}
\left[
-\frac{\mu}{\beta}
\frac{\partial^2}{\partial X_{n}^2}
+
\frac{\mu\beta}{4}
\left(\kappa_{n}^{(a)}\right)^2X_{n}^2
-
\frac{\mu}{2}
\kappa_{n}^{(a)}
\right].
\label{eq:local_FP_harmonic}
\end{align}
Each mode is a shifted harmonic oscillator.
Its zero-point contribution is exactly cancelled by the constant shift, giving
\[
E_{0,a}=0
\]
for every harmonic basin \(a\).
This is the local version of the result discussed in Ref.~\cite{risken1989fokker}: in the low-temperature harmonic approximation, every minimum of the physical potential supports a local zero mode of the Fokker--Planck Hamiltonian.
In Fig.~\ref{fig:vfp_sa}, the bottoms of the two wells differ because the curvatures of \(V_{\rm BO}\) at the two minima differ, not because of their energies \(V_a\).
Moreover, although the wells become stiffer as \(\beta\), the diffusion coefficient \(D_0=\mu/\beta\) decreases by the same factor, so that the zero-point energy does not depend on temperature and compensates the bottom of each well at any \(T\).
Since the curvature shift, \(-\mu\,\mathrm{Tr}\,K^{(a)}/2\), exactly compensates the zero-point energy, every minimum hosts a local zero mode, i.e., a state with zero eigenvalue, irrespective of its depth \(V_a\).
This is the origin of the degeneracy catastrophe of SA.
At finite temperature and in a connected configuration space, the exact Fokker--Planck operator has a unique stationary state,
\[
\psi_{0}(\mathbf x)\propto e^{-\beta V_{\rm BO}(\mathbf x)/2},
\]
and hence a unique exact zero eigenvalue.
However, when the temperature is low, transitions between distinct basins are exponentially suppressed by the intervening barriers.
The local zero modes associated with the different minima are then split only by exponentially small inter-basin couplings.
In the limit \(T\to0\), or equivalently in the limit of infinitely rare barrier crossings, the spectrum develops an \(N_{\min}\)-fold, with $N_{\min}$ the number of local minima, quasi-degeneracy at \(E\simeq0\), as each minimum contributes one local zero mode for the aforementioned reasons.
Thus, from the Hamiltonian point of view, the failure of SA is associated with the collapse of the relevant spectral gap among metastable basin states.

This behavior should be contrasted with QA.
In the QA Hamiltonian used in the main text,
\[
\hat H_{\rm QA}(\lambda)
=
\lambda \hat K
+
\hat V_{\rm BO},
\]
the annealing parameter \(\lambda\) multiplies the quantum kinetic term but does not rescale the physical potential.
Therefore, the potential-energy splitting between two local minima,
\[
\Delta V_{ab}
=
V_{\rm BO}(\mathbf x_a)-V_{\rm BO}(\mathbf x_b),
\]
is independent of \(\lambda\).
Changing \(\lambda\) changes the degree of quantum delocalization and the tunneling matrix elements between basins, but it does not make all classical minima locally degenerate in the same way as the low-temperature Fokker--Planck Hamiltonian of SA.
This distinction is central: in SA, decreasing \(T\) suppresses barrier crossing and produces an exponentially small inter-basin spectral gap, whereas in QA the relative depth of the minima remains fixed while quantum fluctuations are gradually removed.

The advantage of studying the Fokker--Planck operator, or equivalently the associated imaginary-time Hamiltonian, is that one can analyze the annealing process directly through its spectrum.
This avoids sampling limitations and makes it possible to identify, in a controlled way, the low-lying metastable modes responsible for the slow convergence of SA.

\section{Quantum annealing and the harmonic pitfall}\label{app:QA_har_pitfall}

QA is a powerful global-optimization strategy for a broad class of rugged landscapes, yet its performance can be surprisingly poor for one of the simplest optimization problems: the harmonic potential~\cite{stella2005optimization}.
For this case, Ref.~\cite{stella2005optimization} showed that the residual energy of QA decreases only polynomially with the inverse annealing time, and more slowly than in SA or in purely local optimization methods such as conjugate gradient.
This limitation is not specific to globally harmonic systems.
It also affects the final stage of QA in a double-well potential, once the wavefunction has already localized in the deepest basin.

The mechanism is illustrated schematically in Fig.~\ref{fig:qa_gap_analysis}.
During the anneal, the ground-state density progressively becomes a narrow Gaussian centered at the deepest minimum.
At this stage, the gap to states localized in other wells can remain finite because their energy is separated by the classical difference between the minima.
By contrast, the gap to the first excited harmonic state within the same well scales as
$\Delta_{\rm harm}\sim\sqrt{\lambda}\,\hbar\omega$,
and therefore collapses as $\lambda$ is sent to zero.
Thus, the late-time performance of QA can be limited not by inter-well tunneling, but by its universal final approach to a local harmonic oscillator.

A practical way to avoid this harmonic pitfall is to stop the quantum anneal once the density is sufficiently localized and replace the final stage with a local relaxation or fine-tuning method.
Such a hybrid strategy preserves the advantage of quantum delocalization in the global-search stage while using a more efficient local optimizer near the minimum, as suggested, for instance, in Ref.~\cite{fiorentino2026quantum}.

\newpage

\bibliography{main}

\end{document}